\documentclass[11pt,a4paper]{article}
\usepackage[utf8]{inputenc}
\usepackage[round]{natbib} 
\usepackage{epic,eepic,epsfig,amsmath,amssymb,amsthm,enumitem,mathabx}
\usepackage{t1enc,tabularx,subcaption,graphicx}
\usepackage{array}
\usepackage{multirow}
\usepackage{blindtext}

\usepackage[francais,english]{babel}

\usepackage{caption}

\usepackage{color}

\usepackage{bbm}

\usepackage{hyperref}

\def\virgp{\raise 2pt\hbox{,}}

\renewcommand{\leq}{\leqslant}

\def\virgp{\raise 2pt\hbox{,}}
\def\cdotpv{\raise 2pt\hbox{;}}

\def\1{\mathbbm{1}}

\newtheorem{theorem}{Theorem}[section]
\newtheorem{corollary}[theorem]{Corollary}
\newtheorem{proposition}[theorem]{Proposition}
\newtheorem{lemma}[theorem]{Lemma}

\theoremstyle{remark}
\newtheorem{remark}{Remark}[section]

\theoremstyle{definition}

\theoremstyle{definition}

\theoremstyle{definition}

\newcolumntype{M}[1]{>{\centering}m{#1}}

\begin{document}

\title{The Moroccan Public Procurement Game II: Costs under Complete Information}

\vskip 0.5cm

\author{Nizar Riane\footnote{Nizar.Riane@gmail.com}}

\maketitle

\begin{center}
Universit\'e Mohammed V de Rabat, Laboratoire d'\'Economie Appliqu\'ee, FSJESR-Agdal, Rabat, Morocco
\end{center}

\vskip 1cm

\begin{abstract}
Since 2023, Moroccan public works and service contracts are awarded by comparison with a reference price, the midpoint between the estimate of the administration and the mean of the bids: the highest bid that does not exceed it wins and, if every bid exceeds it, the lowest bid wins. We study this rule when the bidders bear costs that are known to all of them. Costs make the discontinuities of the game worse: the game is not better-reply secure in a large region of costs, and the payoffs are never quasiconcave. But costs also create pure equilibria, which do not exist without them. For two bidders, we prove that an equilibrium exists for every pair of costs and we determine all the equilibria: either the efficient bidder bids a pure bid and his rival obtains nothing, or both costs are below the estimate and the equilibrium, in which both bidders obtain a positive payoff, is an explicit mixed one. For $N$ bidders, we characterize the pure equilibria, give necessary and sufficient conditions on the costs for their existence, and prove that an equilibrium exists whenever at most two costs are below the estimate.
\end{abstract}

\vskip 1cm


\vskip 1cm


\vskip 0.5cm

\noindent \textbf{Acknowledgements}: The author thanks Claire David for her insightful remarks, which greatly improved this work, and Youssef Erraji for engaging in discussions with the author on the functioning of the public procurement market.

\vskip 0.5cm

\section{Introduction}

\hskip 0.5cm Public procurement accounts for about $12.7\%$ of GDP in OECD countries \citep{OECD2023}, and the rule by which a contract is awarded is one of the main instruments through which governments shape competition among their suppliers (see \citealp{DecarolisSrhoj2026} for a recent survey). In March 2023, Morocco replaced the lowest-price rule for works and service contracts by a rule based on a \emph{reference price}. The decree \citep{DECRET222431} sets $P=\frac{E+\bar x}{2}$, where $E$ is the estimated cost fixed by the contracting authority and $\bar x$ the mean of the bids, and awards the contract to the highest bid that does not exceed $P$ or, if every bid exceeds $P$, to the lowest bid. The rule belongs to the family of average-bid rules, which several countries use to deter abnormally low bids \citep{Decarolis2018}. These rules soften price competition, but they come at a cost: \citet{Decarolis2018} shows that the average-bid auction resembles a lottery and is less efficient than the first-price auction, and quantifies this loss on Italian data, while \citet{ConleyDecarolis2016} show that it gives groups of bidders an incentive to coordinate their bids in order to move the average.\\

In a companion paper \citep{RianeI}, we studied the Moroccan rule as a strategic game in which the bidders only care about winning. That game is constant-sum, it has no equilibrium in pure strategies, and the classical existence theorems for discontinuous games do not apply to it; explicit mixed equilibria were nevertheless obtained for two players. The present paper introduces what that model leaves out: costs. Bidder~$i$ bears a cost $C_i$ and earns the margin $x_i-C_i$ when he wins with the bid $x_i$.\\

Costs have two opposite effects. On the one hand, they make the discontinuities worse: the game is no longer constant-sum, the sum of the payoffs is no longer upper semicontinuous, the game is not better-reply secure in a large region of costs, in pure as in mixed strategies, and the payoffs are never quasiconcave. On the other hand, costs create pure equilibria, which do not exist without them. A bidder whose cost is high enough no longer wishes to win, and the winner can bid exactly the reference price, because eligibility is defined by the weak inequality $x\le P$: the best eligible bid is attained.\\

Our results are the following. For two bidders, we prove that an equilibrium exists for \emph{every} pair of costs, and we describe it explicitly in each regime: pure, semi-pure (one bidder bids a pure bid while the other randomises) or mixed. We also determine all the equilibria. In each of them, either the efficient bidder bids a pure bid and his rival obtains nothing, or both costs are below $E$ and the equilibrium is a mixed one, which we give explicitly. The equilibrium is unique, in particular, when the two costs are equal. For $N$ bidders, we characterize all the pure equilibria, and we give necessary and sufficient conditions on the costs for their existence. We also prove that an equilibrium, possibly in mixed strategies, exists whenever at most two bidders have a cost below $E$, and in part of the other cases. These existence results do not follow from the general theory: wherever pure equilibria exist, the payoffs are not quasiconcave, and in a large part of these regimes the game is not better-reply secure. The game thus shows how far these sufficient conditions can be from the actual frontier of existence.\\

The mechanism is close to Bertrand competition. Among bids above $E$, the lowest bid wins, as in a price competition: for two bidders whose costs both exceed $E$, the unique equilibrium is the competitive one when the costs are equal, and there is no pure equilibrium when they differ, because the best bid of the efficient bidder, just below the cost of his rival, is not attained. Below $E$, the Moroccan rule departs from Bertrand competition: when his cost advantage is large enough, the most efficient bidder wins at the reference price, which his rivals cannot profitably beat, and the equilibrium is exact rather than approximate.\\

\textbf{Related literature.} Average-bid rules have mostly been studied empirically \citep{Decarolis2018,ConleyDecarolis2016}. On Italian data, \citet{Galavotti2018} find that bids in such auctions depart from the equilibrium prediction in a way that is consistent with a cognitive hierarchy model, a point related to the beauty-contest reading of the Moroccan reform in \citet{Riane2026}. The closest theoretical work is \citet{AlbanoBianchiSpagnolo2006}. In an example with three firms whose costs are common knowledge, they study the rule under which the bid closest to the average from below wins: when the most efficient firm has a large cost advantage, it wins with a pure bid, below the price it would obtain under the lowest-price rule; otherwise, they argue that no pure equilibrium exists and that the firms randomise. Our results make this observation precise for the Moroccan rule, in which the reference price also involves the estimate $E$. For two bidders with costs below $E$, a pure equilibrium exists if and only if the cost advantage of the efficient bidder is large enough ($c_1\ge3c_2$ and $L\ge9c_2$, Proposition~\ref{prop:pure}); the winner then bids below the cost of his rival, hence below the price of the lowest-price rule, and explicit mixed or semi-pure equilibria are given in the other cases. On the existence of equilibria in discontinuous games, we refer to \citet{Reny2020} and to the discussion in \citet{RianeI}.\\

We study the bidding stage only, with a fixed set of bidders: entry, collusion and the execution of the contract, which matter for the evaluation of average-bid rules \citep{DecarolisSrhoj2026}, are left aside. For $N\ge3$, the existence of an equilibrium remains open when the costs are known and at least three bidders have comparable costs below $E$ (Remark~\ref{rem:openN}). The costs are common knowledge throughout; the case where each bidder knows only his own cost is studied in a companion paper. Finally, the bids vary continuously in our model, whereas prices are in practice rounded to two decimals; Subsection~\ref{subsec:centimes} discusses what this changes.\\

The paper is organized as follows. Section~\ref{The game with cost} presents the game with costs. Section~\ref{The Game with Complete Information} studies the game when the costs are known to all the bidders: two bidders in Subsection~\ref{subsec:two-costs}, and $N$ bidders in Subsection~\ref{subsec:N-costs}; Subsection~\ref{subsec:centimes} discusses prices rounded to the centime.

\vskip 0.5cm

\section{The Moroccan Public Procurement Game with Costs\label{The game with cost}}

\hskip 0.5cm Since March 2023, works and service contracts awarded by Moroccan public buyers are no longer attributed to the lowest bidder. The decree \citep{DECRET222431} replaced this rule by a comparison with a benchmark that combines the administration's own evaluation of the contract with the bids themselves. If $E$ denotes the estimated cost fixed by the contracting authority and $\bar{x}$ the arithmetic mean of the submitted bids, this benchmark, called the \emph{reference price}, is the midpoint
\begin{align}
\label{eqn:1}
P &= \frac{E + \bar{x}}{2}.
\end{align}

\noindent Each bid therefore enters the award twice: as a competing offer, and through $\bar{x}$, as a component of the very threshold against which all offers are judged. The winner is designated as follows:

\begin{enumerate}[label=\textit{(\arabic*)}]
\item \label{condition1} only bids lying in the admissible interval $[A,B]$ are considered;
\item \label{condition2} among the bids that do not exceed $P$, the highest one wins;
\item \label{condition3} if every bid exceeds $P$, the lowest one wins;
\item \label{condition4} equal winning bids are separated by a draw.
\end{enumerate}

\noindent A bid $x\le P$ is called \emph{eligible}: rule~\ref{condition2} rewards the eligible bid closest to $P$, and rule~\ref{condition3} the bid closest to $P$ from above when no bid is eligible.\\

With $N$ bidders choosing bids $x_1,\dots,x_N$ in $[A,B]$, where $A<E<B$, the reference price is a function of the whole profile,
\begin{align}
\label{eqn:2}
P(x_1,\dots,x_N)&=\frac{\sum_{i=1}^N x_i + N\,E}{2N},
\end{align}

\noindent and the bidders split into those strictly below, exactly at, and strictly above it:
\begin{align}
\label{eqn:3}
\mathcal N^-=\{ 1\leq j \leq N \, \mid \, x_j < P \} \quad , \quad \mathcal N^0=\{ 1\leq j \leq N \, \mid \, x_j = P \} \quad , \quad \mathcal N^+=\{ 1\leq j \leq N \, \mid \, x_j > P \}.
\end{align}

Rules~\ref{condition2}--\ref{condition4} translate into the following probability that bidder $i$ obtains the contract:
\begin{align}
\label{eqn:4}
g_i(x_1,\dots,x_N) &= \sum_{n=0}^{N-1} \sum_{J_n(i)} \frac{1}{n+1} \prod_{k \in J_n(i)} \mathbf{1}_{\{x_i = x_k\}} \left( \mathbf{1}_{\{ x_i \leq P \}} \prod_{j\neq i, \, j \in (\mathcal N^- \cup \mathcal N^0) \setminus J_n(i)} \mathbf{1}_{\{x_j < x_i\}} + \mathbf{1}_{\{ x_i > P \}} \prod_{j\neq i, \, j \not \in J_n(i)} \mathbf{1}_{\{ x_i < x_j \}}  \right),
\end{align}

\noindent where $J_n(i)$ runs over the subsets of $n$ elements of $\{1,\dots,i-1,i+1,\dots,N\}$, namely the opponents whose bid coincides with $x_i$. The first term in the parentheses is rule~\ref{condition2}: $x_i$ is eligible and no other eligible bid exceeds it. The second term is rule~\ref{condition3}: $x_i$ is not eligible, and neither is any other bid, since all of them are higher. The weight $\frac{1}{n+1}$ is the draw of rule~\ref{condition4}.\\

A bidder cannot compare his bid with $P$ without moving $P$ himself, since a unit increase of $x_i$ raises $P$ by $\frac{1}{2N}$. Solving $x_i=P$ removes this circularity: player $i$ is eligible if and only if his bid does not exceed a threshold computed from the bids of his opponents only,
\begin{align}
\label{eqn:5}
x_i\le P \iff x_i\le t(\mathbf{x}_{-i}),\qquad t(\mathbf{x}_{-i})=\frac{\sum_{j\neq i}x_j+NE}{2N-1}.
\end{align}

\noindent We call $t(\mathbf{x}_{-i})$ the \emph{fixed point} of player $i$; it is the highest eligible bid available to him.\\

The companion paper \cite{RianeI} treats the case where bidders only care about winning, so that the payoff of player $i$ is $g_i$ itself. Since the contract is always awarded, $\sum_{i=1}^N g_i=1$ and the game is constant-sum. It has no pure-strategy equilibrium, and the classical existence criteria for discontinuous games fail; mixed-strategy equilibria are obtained explicitly for two players, while for $N\ge3$ the existence of an equilibrium of the original game remains open.\\

Here bidders care about profit. Bidder $i$ bears a cost $C_i\in[A,B]$, earns the margin $x_i-C_i$ when he wins with the bid $x_i$, and nothing otherwise, so that his expected payoff is
\begin{align}
\label{eqn:6}
\widetilde g_i(x_1,\dots,x_N)=(x_i-C_i)\,g_i(x_1,\dots,x_N).
\end{align}

This modification changes the nature of the game. Since winners now value the contract differently, the game is no longer constant-sum, and the way a tie is resolved affects the total payoff: for $N=2$, $C_1<C_2$ and $a<E$, the payoffs add up to $a-\frac{C_1+C_2}{2}$ at the tie $(a,a)$, whereas, as $x_1\downarrow a$, player~$1$ wins alone (Lemma~\ref{WinningRegion}(i)) and the sum tends to $a-C_1>a-\frac{C_1+C_2}{2}$, so that the sum of the payoffs is not upper semicontinuous. As in \cite{RianeI}, the payoffs are not weakly lower semicontinuous (Subsection~\ref{subsec:N-costs}); in addition, the constant-sum structure, on which several arguments of \cite{RianeI} rest, is lost.\\

Costs, however, also make pure equilibria possible, since a bidder whose cost is high enough no longer wishes to win. For two bidders, we prove that an equilibrium exists for \emph{every} pair of costs and describe it explicitly in each regime (pure, semi-pure or mixed). We also determine all the equilibria (Theorem~\ref{thm:existence}); the equilibrium is unique, in particular, when the two costs are equal. For $N$ bidders, we characterize all pure equilibria, give necessary and sufficient conditions on the costs for their existence, and prove that an equilibrium exists whenever at most two costs are below $E$ (Subsection~\ref{subsec:N-costs}). These results, in which the costs are common knowledge, are established in Section~\ref{The Game with Complete Information}.

\vskip 0.5cm

\section{The Game with Complete Information\label{The Game with Complete Information}}

\hskip 0.5cm In this section, the costs $C_1,\dots,C_N$ are known to all the bidders. We first study two bidders (Subsection~\ref{subsec:two-costs}), for whom an equilibrium is described explicitly in every regime of costs, and then $N$ bidders (Subsection~\ref{subsec:N-costs}). Subsection~\ref{subsec:centimes} discusses prices rounded to the centime.

\subsection{Two bidders\label{subsec:two-costs}}

\hskip 0.5cm Throughout this subsection, $N=2$, $A<E<B$ and $A\le C_1\le C_2\le B$ (this is without loss of generality: player~$1$ is the \emph{low-cost} player, player~$2$ the \emph{high-cost} player). The upper bound $B$ is justified by the fact that a player whose cost is higher than $B$ has no incentive to take part in the game, and the lower bound $A$ expresses the idea behind the public rule of excluding abnormally low costs, which correspond in general to a mediocre quality. A tie gives each player probability $\frac12$ of winning, so a tie at $x=y$ yields the payoff $\frac12(x-C_i)$. We write $g(x,y)=g_1(x,y)$ for the probability that player~$1$ wins with $x$ against $y$, and
\begin{align*}
T(x)=\frac{x+2E}{3},\quad T^{-1}(x)=3x-2E,\quad c_i=E-C_i,\quad L=E-A,\quad W(y)=\{x\in[A,B] \ : \ g(x,y)=1\}
\end{align*}
so that $T(y)=t(y)$ is the fixed point \eqref{eqn:5} for $N=2$, $c_i$ is the margin of a bid equal to $E$ ($c_i>0$ iff $C_i<E$), $L$ is the length of $[A,E]$, and $c_i\le L$. Finally
\begin{align*}
t^\star=\frac{243-36\sqrt{39}}{35}\approx0.519431
\end{align*}
is the root in $]0,1[$ of $35t^2-486t+243=0$, equivalently of
\begin{equation}\label{eq:tstar}
\frac1{1-t}=\frac1{1-t/9}+\frac1{1-t/27}.
\end{equation}
Note that $c_1\ge c_2$, and that $3/t^\star\approx5.775$.

\vskip 0.5cm

\hskip 0.5cm The cost pair $(C_1,C_2)$, $C_1\le C_2$, falls into exactly one of the regimes of the following table, which says, for each kind of equilibrium, whether it exists and under which condition. In a semi-pure equilibrium $(\delta_x,\nu)$, player~$1$ bids the pure bid $x$ and player~$2$ draws his bid from a law $\nu$ which is not a point mass. In a mixed equilibrium, neither player bids a pure bid; by Proposition~\ref{prop:onepure}, these are exactly the equilibria in which both players obtain a positive payoff. The number $\bar\sigma$, with $0.611\,c_1<\bar\sigma\le c_1$, is given by \eqref{eq:sigmabar}.

\begin{center}\small
\renewcommand{\arraystretch}{1.35}
\begin{tabular}{@{}p{3.6cm}p{2.3cm}p{2.6cm}p{2.6cm}p{2.6cm}@{}}
\hline
\textbf{Regime} & \textbf{Pure equilibrium} & \textbf{Semi-pure equilibrium} & \textbf{Mixed equilibrium} & \textbf{Unique equilibrium}\\\hline
\textbf{R1}: $E\le C_1=C_2$ & yes & no & no & yes\\[4pt]
\textbf{R2}: $E\le C_1<C_2$ & no & yes & no & no\\[4pt]
\textbf{R3}: $C_1<E\le C_2$ & yes & yes & no & no\\[4pt]
\textbf{R4}: $C_2<E$, with & & & & \\[2pt]
\quad R4a: $c_1<3c_2$ & no & no & yes & yes\\[4pt]
\quad R4b: $c_1\ge3c_2$, $L\ge9c_2$ & yes & iff $c_1>3c_2$ & iff $c_1<\frac3{t^\star}c_2$ & no\\[4pt]
\quad R4c: $c_1\ge3c_2$, $L<9c_2$ & no & iff $\bar\sigma\ge3c_2$ & iff $c_1<\frac3{t^\star}c_2$ & iff $\bar\sigma<3c_2$\\[2pt]\hline
\end{tabular}
\end{center}

\vskip 0.5cm

\begin{theorem}{\textbf{equilibria for two players}\label{thm:existence}\\}
Let $A<E<B$ and $A\le C_1\le C_2\le B$. The game with costs has a Nash equilibrium. In each regime, the kinds of equilibria that exist, and the conditions under which they exist, are those of the table above; all the equilibria are described in Subsubsections~\ref{subsec:R1} to~\ref{subsec:R4}.
\end{theorem}

\vskip 0.5cm

\begin{proof}
The proof is given regime by regime in Subsubsections~\ref{subsec:R1} to~\ref{subsec:R4}.
\begin{itemize}
\item \emph{Existence.} In regime R1, $(C,C)$ is an equilibrium (Proposition~\ref{prop:R1}); in regime R2, see Corollary~\ref{thm:both-above-E}; in regimes R3 and R4b, the set of pure equilibria is non-empty (Proposition~\ref{prop:pure}); in regime R4a, $c_1<3c_2<\frac3{t^\star}c_2$ and Theorem~\ref{thm:mixed-costs} applies. In regime R4c, Theorem~\ref{thm:mixed-costs} applies if $c_1<\frac3{t^\star}c_2$; otherwise $\bar\sigma>0.611\,c_1\ge0.611\cdot\frac3{t^\star}\,c_2>3c_2$, and Theorem~\ref{thm:allR4}(a) gives a semi-pure equilibrium.
\item \emph{No other kind of equilibrium.} In regime R1, this is Proposition~\ref{prop:R1}; in regimes R2 and R3, Proposition~\ref{prop:onepure}(a) together with Propositions~\ref{prop:R2}, \ref{prop:R3} and~\ref{prop:sustain}; in regime R4, Theorem~\ref{thm:allR4}.
\end{itemize}
\end{proof}

\vskip 0.5cm

\subsubsection{Preliminaries\label{subsubsec:prelim2}}

\hskip 0.5cm The following lemma describes, for a given bid of the opponent, the set of winning bids.

\vskip 0.5cm

\begin{lemma}{\textbf{winning regions}\label{WinningRegion}\\}
Let two bids $x,y\in[A,B]$ be given and let $P=\frac{2E+x+y}{4}$. Then:
\begin{enumerate}
\item[(i)] If $y<E$, bid $x$ wins iff $x<3y-2E$ or $y<x\le T(y)$. Equivalently: $x$ wins iff
$y>T(x)$ or $3x-2E\le y<x$. The largest winning bid is $T(y)$ (attained).
\item[(ii)] If $y\ge E$, bid $x$ wins iff $x<y$. The supremum of winning bids is not attained.
\item[(iii)] A bid $x\ge E$ never beats a bid $y<E$. A bid $x<E$ always beats a bid $y\ge E$.
\end{enumerate}
\end{lemma}

\vskip 0.5cm

\begin{proof}
We have $x\le P\iff x\le T(y)$ and $y\le P\iff y\le T(x)\iff x\ge3y-2E$. The rules are: if exactly one bid is $\le P$ it wins; if both are $\le P$ the larger wins; if both are $>P$ the smaller wins.

\begin{enumerate}
\item[(i)]\emph{Case $y<E$} (so $3y-2E<y<T(y)$). If $x<y$, then $x\le T(y)$, so $x\le P$; if $x\ge3y-2E$ then $y\le P$ too and the larger bid $y$ wins, whereas if $x<3y-2E$ then $y>P$ and $x$ wins. If $x>y$, then $y>3y-2E$, so $y\le P$; if $x\le T(y)$ both are $\le P$ and $x$ is larger, so $x$ wins; if $x>T(y)$ then $x>P\ge y$ and $y$ wins. The equivalent form follows from $x<3y-2E\iff y>T(x)$ and $x\le T(y)\iff y\ge3x-2E$.

\item[(ii)]\emph{Case $y\ge E$} (so $T(y)\le y\le3y-2E$). If $x<y$, then $x<3y-2E$ so $y>P$; if $x\le T(y)$ then $x\le P<y$ and $x$ wins, and if $x>T(y)$ both are $>P$ and the smaller $x$ wins. If $x>y$, then $x>T(y)$ so $x>P$; if $x\ge3y-2E$ then $y\le P$ and $y$ wins, otherwise both are $>P$ and the smaller $y$ wins. So $x$ wins iff $x<y$.

\item[(iii)] follows from (i) and (ii): if $y<E$, a winning $x$ satisfies $x<3y-2E<E$ or $x\le T(y)<E$.
\end{enumerate}
\end{proof}

\vskip 0.5cm

\hskip 0.5cm A mixed strategy is a Borel probability measure on $[A,B]$. For a bid $x$ of player~$i$ and a mixed strategy $\mu_j$ of his opponent we write $\widetilde g_i(x,\mu_j)=\int\widetilde g_i(x,y)\,d\mu_j(y)$, and $G_i(\mu_1,\mu_2)$, or simply $G_i$, for the payoff of player~$i$ at the profile $(\mu_1,\mu_2)$. At an equilibrium, $\widetilde g_i(x,\mu_j)\le G_i(\mu_1,\mu_2)$ for every bid $x$, and since $\int\widetilde g_i(x,\mu_j)\,d\mu_i(x)=G_i(\mu_1,\mu_2)$, equality holds for $\mu_i$-almost every $x$. The bid $C_i$ gives player~$i$ the payoff $0$ whatever his opponent does, so that $G_i(\mu_1,\mu_2)\ge0$. Finally, by Lemma~\ref{WinningRegion}(ii), against a bid $y\ge E$ a bid $x$ wins iff $x<y$.\\

We shall often use the \emph{distances} $\zeta=E-x$, which are negative for bids above $E$. By Lemma~\ref{WinningRegion}, a bid at distance $\zeta$ beats a bid at distance $\zeta'$ iff
\begin{align}\label{eq:dist}
\zeta'<\zeta/3\ \text{ or }\ \zeta<\zeta'\le3\zeta\qquad(\zeta>0),\qquad\qquad \zeta'<\zeta\qquad(\zeta\le0).
\end{align}
For $x<E$ let
\begin{align*}
\mathcal K(x)=\bigl\{y\in[A,B]\ :\ 3x-2E\le y<x\ \text{ or }\ y>T(x)\bigr\}
\end{align*}
be the set of bids of player~$2$ that lose against $x$ (by Lemma~\ref{WinningRegion}(i), $y$ beats $x$ iff $y<3x-2E$ or $x<y\le T(x)$, and $y=x$ is a tie), and, for a probability measure $\nu$ on $[A,B]$, let $g(x',\nu)=\int g(x',y)\,d\nu(y)$ be the probability that the bid $x'$ of player~$1$ wins against $\nu$.

\vskip 0.5cm

\hskip 0.5cm The two following results hold in all the regimes.

\vskip 0.5cm

\begin{lemma}{\textbf{no bid above the estimate when both payoffs are positive}\label{lem:upper}\\}
Let $(\mu_1,\mu_2)$ be an equilibrium with $G_1>0$ and $G_2>0$. Then $\mu_1(]E,B])=\mu_2(]E,B])=0$.
\end{lemma}

\vskip 0.5cm

\begin{proof}
Let $z_i^+=\max\operatorname{supp}\mu_i$, and suppose that $\mu_1(]E,B])>0$, so that $z_1^+>E$. By Lemma~\ref{WinningRegion}(ii) and (iii), a bid $x>E$ beats a bid $y$ iff $y>x$, ties being shared. If $z_2^+<z_1^+$, the bids of player~$1$ in $]\max(E,z_2^+),z_1^+]$, a set of positive $\mu_1$-measure, beat no bid of player~$2$ and give $0<G_1$, a contradiction. So $z_2^+\ge z_1^+>E$, and the same argument with the roles exchanged gives $z_1^+\ge z_2^+$. Hence $z_1^+=z_2^+=:z^+>E$.
\begin{itemize}
\item If neither measure has an atom at $z^+$, a bid $x\in\,]\max(E,z^+-\varepsilon),z^+]$ wins only against bids $y\ge x$, hence gives at most $(B-C_i)\,\mu_j(]z^+-\varepsilon,z^+])$, which tends to $0$ with $\varepsilon$. As $\mu_i(]z^+-\varepsilon,z^+])>0$, we get $G_i=0$, a contradiction.
\item If $\mu_1(\{z^+\})>0$ and $\mu_2(\{z^+\})=0$, the bid $z^+$ of player~$1$ wins with probability $0$ and gives $0<G_1$, which contradicts the atom. If $\mu_1(\{z^+\})>0$ and $\mu_2(\{z^+\})=r>0$, the bid $z^+$ gives $\frac r2(z^+-C_1)=G_1>0$, whereas $z^+-\varepsilon$ gives at least $r(z^+-\varepsilon-C_1)$, which is larger for $\varepsilon$ small: again a contradiction. The case of an atom of $\mu_2$ is symmetric.
\end{itemize}
The case $\mu_2(]E,B])>0$ is the same.
\end{proof}

\vskip 0.5cm

\begin{proposition}{\textbf{the efficient bidder bids a pure bid}\label{prop:onepure}\\}
Let $(\mu_1,\mu_2)$ be an equilibrium.
\begin{enumerate}
\item[(a)] If $\max(C_1,E)\le C_2$ and $C_1<C_2$ (regimes R2 and R3), then player~$1$ bids a pure bid $x$, and the payoffs are $(x-C_1,0)$. Hence Propositions~\ref{prop:R2}(b) and~\ref{prop:R3} describe all the equilibria of these regimes.
\item[(b)] Let $C_2<E$ (regime R4). The equilibria with $G_2=0$ are the profiles $(\delta_x,\nu)$ such that $C_1\le x\le3C_2-2E$, $\nu(\mathcal K(x))=1$, and
\begin{align}\label{eq:deter}
(x'-C_1)\,g(x',\nu)\le x-C_1\qquad\text{for every }x'\in\,]x,B].
\end{align}
Their payoffs are $(x-C_1,0)$. In the other equilibria, $G_1>0$ and $G_2>0$.
\end{enumerate}
\end{proposition}

\vskip 0.5cm

\begin{proof}
A bid of player~$k$ below $C_k$ which is played loses almost surely, since $G_k\ge0$ and $C_k$ gives $0$.
\begin{itemize}
\item\emph{Step 1: $G_1=0$.} Then every bid $x'\in\,]C_1,B]$ wins with probability $0$. If $C_1\ge E$, this gives $\mu_2(]C_1,B])=0$; so the bids of player~$2$ are at most $C_1<C_2$ and lose, and player~$1$ wins almost surely with a margin which must be $0$, that is with the bid $C_1$; but $C_1\ge E$ beats no bid $y\le C_1$, a contradiction. If $C_1<E$, the distances beaten by some $\zeta\in\,]0,c_1[$ are, by \eqref{eq:dist}, all those smaller than $3c_1$; as countably many $\zeta$ suffice, player~$2$ bids at a distance at least $3c_1$ almost surely. This distance exceeds $c_2$, so player~$2$ loses, and player~$1$ wins with the bid $C_1$. Thus $\mu_1=\delta_{C_1}$, $G_2=0$ and the payoffs are $(0,0)$.

\item\emph{Step 2: $G_1>0$ and $G_2=0$.} Put $x^0=C_2$ if $C_2\ge E$, and $x^0=3C_2-2E$ if $C_2<E$. Every bid $y\in\,]C_2,B]$ wins with probability $0$. If $C_2\ge E$, this gives $\mu_1(]C_2,B])=0$; if $C_2<E$, player~$1$ bids at a distance at least $3c_2$, as in Step~1. So $\mu_1(]x^0,B])=0$. Moreover, by \eqref{eq:dist}, a bid $x<x^0$ of player~$1$ beats the bid $C_2$; as player~$2$ loses almost surely when he does not bid $C_2$, $\mu_1$-almost every $x$ beats $\mu_2$-almost every $y\ne C_2$ (Fubini); hence $\mu_1$-almost every $x<x^0$ wins almost surely, and gives $x-C_1=G_1$. Hence $\mu_1$ is carried by $x^0$ and by one point $x^\ast<x^0$.

Suppose that $\mu_1$ charges both points. Then $x^\ast$ and $x^0$ beat $\mu_2$-almost every $y\ne C_2$. If $C_2\ge E$, a bid $y$ beaten by $x^0=C_2$ is larger than $C_2$; so $y\ge C_2$ almost surely, and every $x'<x^0$ wins almost surely. If $C_2<E$, the distances beaten by $3c_2$ are smaller than $c_2$ or in $]3c_2,9c_2]$; so a distance $\zeta>3c_2$ beats all of them except those of $]3c_2,\zeta]$, and it beats $c_2$. In both cases the payoff of $x'<x^0$ tends to $x^0-C_1>x^\ast-C_1=G_1$ as $x'\to x^0$, a contradiction. Hence $\mu_1$ charges only one of the two points; call it $x$, so that $\mu_1=\delta_x$ with $x\in\{x^\ast,x^0\}$; if $x=x^\ast$, $x$ wins almost surely. If $x=x^0$ and $\mu_2(\{C_2\})>0$, the bid $x$ does not win almost surely, since it does not beat the bid $C_2$ (a tie if $C_2\ge E$, and a loss if $C_2<E$, as $C_2=T(x^0)$), while the bids $x'<x$ close to $x$ give payoffs tending to $x-C_1$, by the same argument: a contradiction. So $x$ wins almost surely and $G_1=x-C_1$.

\item\emph{Step 3: $G_2>0$ implies $C_2<E$.} Let $G_2>0$; then $G_1>0$ by Step~1. If $C_2\ge E$, the bids that player~$2$ plays have a positive margin, so they exceed $C_2\ge E$, which contradicts Lemma~\ref{lem:upper}.
\end{itemize}
This proves (a), and the necessity in (b): $x\le x^0=3C_2-2E$ by the beginning of Step~2, which does not use $G_1>0$; $\nu=\mu_2$ is carried by the bids which lose against $x$; and \eqref{eq:deter} says that player~$1$ has no better bid above $x$. Conversely, let $(\delta_x,\nu)$ be as in (b). The bids of player~$2$ that beat or tie $x$ are at most $\max(x,T(x))\le C_2$, so his best payoff is $0$, and $\nu$ gives it. Player~$1$ obtains $x-C_1$, a bid $x'<x$ gives at most $\max(0,x'-C_1)$, and a bid $x'>x$ gives at most $x-C_1$ by \eqref{eq:deter}.
\end{proof}

\vskip 0.5cm

\subsubsection{Regime R1: $E\le C_1=C_2$\label{subsec:R1}}

\begin{proposition}{\textbf{uniqueness in regime R1}\label{prop:R1}\\}
Let $A<E<B$ and $E\le C_1=C_2=C\le B$. Then $(C,C)$ is a Nash equilibrium, with payoffs $(0,0)$, and it is the unique Nash equilibrium of the game with costs, among all profiles of mixed strategies.
\end{proposition}

\vskip 0.5cm

\begin{proof}
Let $(\mu_1,\mu_2)$ be an equilibrium, $G_i=G_i(\mu_1,\mu_2)$, and $z_i^-=\min\operatorname{supp}\mu_i$.

\begin{itemize}
\item\emph{Step 1: $G_1=G_2=0$.} Suppose $G_1>0$. A bid $x\le C$ gives at most $0$, so $\mu_1$-almost every bid is $>C$, and $z_1^-\ge C$. If $z_1^-=C$, then $\mu_1(]C,C+\varepsilon[)>0$ for every $\varepsilon>0$, whereas the bids of this interval give at most $\varepsilon$, a contradiction for $\varepsilon<G_1$. Hence $z_1^->C$. A bid $y\in\,]C,z_1^-[$ of player~$2$ satisfies $y\ge E$ and $y<x$ for $\mu_1$-almost every $x$, so it wins almost surely and gives $y-C>0$: hence $G_2>0$. Since $\mu_1(]C,B])=1$ and $C\ge E$, this contradicts Lemma~\ref{lem:upper}. Hence $G_1=0$, and in the same way $G_2=0$.

\item\emph{Step 2: $\mu_1=\mu_2=\delta_C$.}
\begin{enumerate}
\item If $\mu_j(]C,B])>0$, there is $x\in\,]C,B[$ with $\mu_j(]x,B])>0$; since $x\ge E$, the bid $x$ beats every $y>x$, so $\widetilde g_i(x,\mu_j)\ge(x-C)\mu_j(]x,B])>0=G_i$, a contradiction. Hence $\mu_1([A,C])=\mu_2([A,C])=1$.
\item Suppose $\mu_2(\{C\})>0$. A bid $x<C$ of player~$1$ beats the bid $C\ge E$, so it wins with positive probability with the margin $x-C<0$, and gives less than $0=G_1$. Hence $\mu_1([A,C[)=0$, and $\mu_1=\delta_C$ by (a). Exchanging the roles, $\mu_2=\delta_C$. The case $\mu_1(\{C\})>0$ is the same.
\item If $\mu_1(\{C\})=\mu_2(\{C\})=0$, then $\mu_i([A,C[)=1$, and $\mu_i$-almost every bid gives $0$ with a negative margin, so it wins with probability $0$. Then $\int(g_1+g_2)\,d(\mu_1\otimes\mu_2)=0$, which is impossible since $g_1+g_2=1$.
\end{enumerate}
\end{itemize}
Conversely, against $y=C\ge E$, a bid $x<C$ wins (Lemma~\ref{WinningRegion}(ii)) with margin $x-C<0$, a bid $x>C$ loses, and $x=C$ ties with payoff $0$. So no deviation is profitable, and symmetrically for player~$2$: $(C,C)$ is an equilibrium.
\end{proof}

\vskip 0.5cm

\subsubsection{Regime R2: $E\le C_1<C_2$}

\hskip 0.5cm By Proposition~\ref{prop:onepure}(a), player~$1$ bids a pure bid in every equilibrium. The next proposition shows that there is no pure equilibrium, and describes all the equilibria.

\vskip 0.5cm

\begin{proposition}{\textbf{equilibria in regime R2}\label{prop:R2}\\}
Assume $A<E\le C_1<C_2\le B$.
\begin{enumerate}
\item[(a)] There is no pure equilibrium.
\item[(b)] Let $x\in[A,B]$ and let $\nu$ be a probability measure on $[A,B]$. The profile $(\delta_x,\nu)$ is a Nash equilibrium iff $C_1<x\le C_2$, $\nu(]x,B])=1$ and
\begin{align}\label{eq:R2cond}
(x'-C_1)\Bigl(\nu(]x',B])+\tfrac12\,\nu(\{x'\})\Bigr)\le x-C_1\qquad\text{for every }x'\in\,]x,B].
\end{align}
The payoffs are then $(x-C_1,0)$.
\end{enumerate}
\end{proposition}

\vskip 0.5cm

\begin{proof}
\begin{enumerate}
\item[(a)] Let $(x,y)$ be a pure equilibrium; both payoffs are $\ge0$.
\begin{enumerate}
\item[\emph{No tie:}] If $x=y=a<C_2$, player~$2$ gets $\frac12(a-C_2)<0$, a contradiction. If $a\ge C_2>C_1\ (\ge E)$, player~$1$ deviates to $a-\varepsilon$, which wins by Lemma~\ref{WinningRegion}(ii) and gives $a-\varepsilon-C_1>\frac12(a-C_1)$ for small $\varepsilon$, a contradiction. So there is a unique winner and the loser has payoff $0$.

\item[\emph{Player~2 cannot win:}] If player~$2$ wins at $y$, then $y\ge C_2\ge E$ (otherwise his payoff is negative). Player~$1$ then deviates to any $x'\in\,]C_1,y[$, which wins with a positive margin, a contradiction.

\item[\emph{Player~1 cannot win:}] If player~$1$ wins at $x$, then $x\ge C_1\ge E$. By Lemma~\ref{WinningRegion}(iii), $y\ge E$, and by (ii) $x<y$. Then $x'=\frac{x+y}2$ wins with a larger margin, a contradiction.
\end{enumerate}

\item[(b)] \emph{Necessity.} Let $(\delta_x,\nu)$ be an equilibrium.
\begin{itemize}
\item\emph{Player~2.} If $x<E$, every bid of player~$2$ that beats $x$ is below $E$ (Lemma~\ref{WinningRegion}(iii)), hence has a negative margin, and the tie gives $\frac12(x-C_2)<0$; so $\nu$-almost every bid loses, and player~$1$ wins almost surely with the margin $x-C_1<0$, whereas the bid $C_1$ gives $0$: a contradiction. Hence $x\ge E$. By Lemma~\ref{WinningRegion}(ii), a bid $y<x$ wins and gives $y-C_2$, the tie gives $\frac12(x-C_2)$, and a bid $y>x$ loses. If $x>C_2$, the supremum $x-C_2>0$ is not attained, so $x\le C_2$, the best payoff of player~$2$ is $0$, and it is attained only by the bids $y>x$ and, if $x=C_2$, by $y=x$. Hence $\nu([x,B])=1$ and $\nu(\{x\})=0$ unless $x=C_2$.
\item\emph{Player~1.} Since $\nu$ is carried by $[x,B]\subset[E,B]$, Lemma~\ref{WinningRegion}(ii) gives, for every bid $x'$,
\begin{align*}
\widetilde g_1(x',\nu)=(x'-C_1)\Bigl(\nu(]x',B])+\tfrac12\,\nu(\{x'\})\Bigr).
\end{align*}
If $x\le C_1$, then $x<C_2$, so $\nu(]x,B])=1$ and the bid $x$ gives $x-C_1\le0$: if $x<C_1$ the bid $C_1$ gives more, and if $x=C_1$ some $x'\in\,]C_1,B[$ with $\nu(]x',B])>0$ gives a positive payoff. Hence $x>C_1$. If $\nu(\{x\})=p>0$, the bid $x$ gives $(x-C_1)(1-\frac p2)$, whereas $x-\varepsilon$ wins almost surely and gives $x-\varepsilon-C_1$, which is larger for $\varepsilon$ small. Hence $\nu(]x,B])=1$, the bid $x$ gives $x-C_1$, and \eqref{eq:R2cond} expresses that no bid $x'>x$ gives more.
\end{itemize}
\emph{Sufficiency.} Since $x\ge C_1\ge E$ and $x\le C_2$, the analysis of player~$2$ above shows that every bid in $]x,B]$ is a best reply, so $\nu$ is a best reply. The bid $x$ gives $x-C_1$ to player~$1$, a bid $x'<x$ gives at most $x'-C_1<x-C_1$, and a bid $x'>x$ gives at most $x-C_1$ by \eqref{eq:R2cond}.
\end{enumerate}
\end{proof}

\vskip 0.5cm

\hskip 0.5cm In particular, there is a family of explicit equilibria. For $\hat{x}\in\,]C_1,B[$, let $q=\frac{\hat{x}-C_1}{B-C_1}$ and let $\nu_{\hat{x}}$ be the law on $[\hat{x},B]$ with cdf
\begin{align*}
F_{\hat{x}}(y)=\begin{cases}0,&y<\hat{x},\\[2pt]
1-\dfrac{\hat{x}-C_1}{y-C_1},&\hat{x}\le y<B,\\[8pt]
1,&y\ge B,\end{cases}
\end{align*}
that is, an atomless part on $[\hat{x},B[$ and an atom of mass $q$ at $B$. It has no atom at $\hat{x}$ (since $F_{\hat{x}}(\hat{x})=0$).

\vskip 0.5cm

\begin{corollary}{\textbf{explicit semi-pure equilibria in regime R2}\label{thm:both-above-E}\\}
Assume $A<E\le C_1<C_2\le B$. For every $\hat{x}\in\,]C_1,C_2]$ with $\hat{x}<B$, the profile $(\delta_{\hat{x}},\nu_{\hat{x}})$ is a Nash equilibrium with payoffs $(\hat{x}-C_1,\,0)$. In particular player~$1$ can obtain every payoff in $]0,C_2-C_1]$ (the maximum for $\hat{x}=C_2<B$).
\end{corollary}

\vskip 0.5cm

\begin{proof}
Since $\nu_{\hat x}$ has no atom at $\hat x$, $\nu_{\hat x}(]\hat x,B])=1$. For $x'\in\,]\hat x,B[$, $\nu_{\hat x}(]x',B])=1-F_{\hat x}(x')=\frac{\hat x-C_1}{x'-C_1}$ and $\nu_{\hat x}(\{x'\})=0$, so the left-hand side of \eqref{eq:R2cond} equals $\hat x-C_1$; for $x'=B$ it equals $\frac12\,q\,(B-C_1)=\frac12(\hat x-C_1)$. Proposition~\ref{prop:R2}(b) applies.
\end{proof}

\vskip 0.5cm

\begin{remark}
The restriction $\hat{x}<B$ matters only if $C_2=B$ (for $\hat{x}=B$ the law $\nu_{\hat{x}}$ would be $\delta_B$ and player~$1$ would only get $\frac12(B-C_1)$ from a tie). The pure $\varepsilon$-equilibrium $(C_2-\varepsilon,C_2)$ is the limit $\hat{x}\uparrow C_2$ in payoff terms, but it is no longer needed: the equilibrium above is exact.
\end{remark}

\vskip 0.5cm

\subsubsection{Regime R3: $C_1<E\le C_2$\label{subsec:R3}}

\paragraph{Pure equilibria.}

\hskip 0.5cm The next proposition holds whenever $C_1<E$; it is used again in regime R4.

\vskip 0.5cm

\begin{proposition}{\textbf{pure equilibria when $C_1<E$}\label{prop:pure}\\}
Let $A<E<B$, $A\le C_1\le C_2\le B$ and $C_1<E$. The set of pure equilibria is
\begin{align*}
\mathcal E=\Bigl\{(x,\,3x-2E)\;:\;\max\bigl(C_1,T(A)\bigr)\le x\le 3C_2-2E,\ x<E\Bigr\},
\end{align*}
and the payoffs are $(x-C_1,\,0)$. It is non-empty whenever $C_2\ge E$. If $C_2<E$ it is non-empty iff $c_1\ge3c_2$ and $L\ge9c_2$ (in particular it is empty for $C_1=C_2$).
\end{proposition}

\vskip 0.5cm

\begin{proof}
Bidding $C_k \leq B$ guarantees a payoff $\ge0$ to player $k$; hence in any equilibrium both payoffs are $\ge0$.

Let $(x,y)$ be an equilibrium.
\begin{itemize}
\item \emph{Step 1: no tie.} Suppose $x=y=a$. If $a<C_1$, player~$1$'s payoff is negative. If $C_1\le a<E$, player~$1$ deviates to $T(a)>a$, which wins and gives $T(a)-C_1>\frac{1}{2}(a-C_1)$. If $a\ge E$, then $a>C_1$ and player~$1$ deviates to $a-\varepsilon$, which wins and gives more than $\frac{1}{2}(a-C_1)$ for small $\varepsilon$. Each case is a contradiction. So there is a unique winner and the loser has payoff $0$.

\item\emph{Step 2: player~1 wins.} Suppose player~$2$ wins at $y$. If $y\ge E$, player~$1$ deviates to some $x'\in\,]C_1,y[$ (non-empty as $C_1<E\le y$), which wins with a positive margin. If $y<E$, then $y\ge C_2$ (else $\widetilde{g}_2<0$), and player~$1$ deviates to $T(y)$, which wins with margin $T(y)-C_1>y-C_1\ge C_2-C_1\ge0$. Both are profitable, a contradiction.

\item\emph{Step 3: $x<E$, $y<E$ and $y=3x-2E$.} If $x\ge E$, by Lemma~\ref{WinningRegion}(iii) $y\ge E$ and $x<y$, and $\frac{x+y}2$ is a better winning reply. So $x<E$. If $y\ge E$, then $x<y$ and again $\frac{x+y}2$ is a better winning reply. So $y<E$; then $x\in W(y)$ and $\max W(y)=T(y)$, and if $x<T(y)$ the bid $T(y)$ is a strictly better winning reply. Hence $x=T(y)$, i.e.\ $y=3x-2E$. The constraints $y\ge A$ and $\widetilde g_1\ge0$ give $x\ge T(A)$ and $x\ge C_1$.

\item\emph{Step 4: player~2 has no profitable deviation} iff no winning bid has a positive margin. Against $x<E$ the winning bids are $[A,3x-2E[\,\cup\,]x,T(x)]$ (Lemma~\ref{WinningRegion}(i)), with maximum $T(x)$, so the condition is $T(x)\le C_2$, i.e.\ $x\le3C_2-2E$. (A tie at $y'=x$ gives $\frac12(x-C_2)<0$ since $x<E$ and $x\le 3C_2-2E$.)

\item\emph{Converse.} If $(x,3x-2E)$ satisfies the constraints, then $x=T(y)=\max W(y)\ge C_1$ is a best reply for player~$1$, and by Step~4 player~$2$ cannot gain.

\item\emph{Non-emptiness.} If $C_2\ge E$, then $3C_2-2E\ge E>\max(C_1,T(A))$, so $x=\max(C_1,T(A))$ works. If $C_2<E$, then $3C_2-2E<C_2<E$, so $x<E$ is automatic, and $\max(C_1,T(A))\le3C_2-2E$ is equivalent to $C_1\le3C_2-2E\iff c_1\ge3c_2$ and $T(A)\le3C_2-2E\iff A\le9C_2-8E\iff L\ge9c_2$.
\end{itemize}
\end{proof}

\vskip 0.5cm

\hskip 0.5cm In regime R3 ($C_1<E\le C_2$), $\mathcal E$ is non-empty: for instance, $x=\max(C_1,T(A))$, $y=3x-2E$ is an equilibrium with payoffs $(x-C_1,0)$.

\paragraph{Semi-pure equilibria.}

\hskip 0.5cm By Proposition~\ref{prop:onepure}(a), player~$1$ bids a pure bid in every equilibrium; the next proposition describes these equilibria.

\vskip 0.5cm

\begin{proposition}{\textbf{equilibria in regime R3}\label{prop:R3}\\}
Assume $A\le C_1<E\le C_2\le B$. Let $x\in[A,B]$ and let $\nu$ be a probability measure on $[A,B]$. The profile $(\delta_x,\nu)$ is a Nash equilibrium iff one of the following holds:
\begin{enumerate}
\item[(a)] $C_1\le x<E$, $\nu(\mathcal K(x))=1$, and \eqref{eq:deter} holds;
\item[(b)] $E\le x\le C_2$, $\nu(]x,B])=1$, and \eqref{eq:R2cond} holds.
\end{enumerate}
The payoffs are then $(x-C_1,0)$.
\end{proposition}

\vskip 0.5cm

\begin{proof}
\emph{Case $x<E$.} Every bid of player~$2$ that beats $x$ lies below $E\le C_2$, and the tie gives $\frac12(x-C_2)<0$, so the best payoff of player~$2$ is $0$, attained exactly on $\mathcal K(x)$: $\nu$ is a best reply iff $\nu(\mathcal K(x))=1$. Then $x$ wins almost surely and gives $x-C_1$. If $x<C_1$, the bid $C_1$ gives $0>x-C_1$; if $x\ge C_1$, a bid $x'<x$ gives at most $\max(0,x'-C_1)\le x-C_1$. Hence $x$ is a best reply iff $x\ge C_1$ and no bid $x'>x$ gives more than $x-C_1$, that is \eqref{eq:deter}, which is (a).

\emph{Case $x\ge E$.} The proof of Proposition~\ref{prop:R2}(b) applies word for word, with $x>C_1$ now automatic since $C_1<E\le x$; it gives (b). (A bid $x'<E$ of player~$1$ beats every bid of $[E,B]$, by Lemma~\ref{WinningRegion}(iii), so the formula for $\widetilde g_1(x',\nu)$ used there remains valid.)
\end{proof}

\vskip 0.5cm

\hskip 0.5cm For $\hat x\in[E,C_2]$ with $\hat x<B$, the profile $(\delta_{\hat x},\nu_{\hat x})$ of Corollary~\ref{thm:both-above-E} satisfies (b): the computation of its proof only uses $\hat x>C_1$.\\

It remains to know for which bids $x<E$ player~$2$ can deter player~$1$ from bidding more than $x$, that is, for which $x$ condition \eqref{eq:deter}, which is condition (a) of Proposition~\ref{prop:R3}, can be satisfied. Let $C_1<E$, recall that $L=E-A\ge c_1$, and put
\begin{align}\label{eq:sigmabar}
\bar\sigma=\begin{cases}c_1,&L\ge3c_1,\\[4pt]
9c_1-\tfrac43L-\sqrt{\bigl(9c_1-\tfrac43L\bigr)^2-9c_1^2}\,,&L<3c_1.\end{cases}
\end{align}

\vskip 0.5cm

\begin{proposition}{\textbf{the bids that can be sustained}\label{prop:sustain}\\}
Let $C_1<E$ and $x=E-\sigma$ with $0<\sigma\le c_1$. There is a probability measure $\nu$ carried by $\mathcal K(x)$ and satisfying \eqref{eq:deter} if and only if $\sigma\le\bar\sigma$. One can take $\nu=\delta_{3x-2E}$ if $\sigma\le L/3$, and, if $L/3<\sigma\le\bar\sigma$,
\begin{align*}
\nu=\omega\,\delta_A+\nu_h,\qquad\omega=\frac{c_1-\sigma}{c_1-L/3},
\end{align*}
where $\nu_h$ is atomless, carried by the distances of $[L/9,\sigma/3]$, and gives the distances smaller than $u$ the mass $\frac{c_1-\sigma}{c_1-3u}-\omega$. Moreover $\bar\sigma\ge\frac{23-8\sqrt7}3\,c_1\approx0.611\,c_1$.
\end{proposition}

\vskip 0.5cm

\begin{proof}
If $\sigma\le L/3$, the distance $3\sigma\le L$ is available, and no distance smaller than $\sigma$ beats it. Let $\sigma>L/3$. If $\sigma=c_1$, \eqref{eq:deter} says that every $x'>C_1$ loses, and Step~1 of the proof of Proposition~\ref{prop:onepure} gives $\nu$ a distance at least $3c_1>L$, which is impossible; and $\bar\sigma<c_1$ in this case. Let now $L/3<\sigma<c_1$, and put $\varphi(u)=\frac{c_1-\sigma}{c_1-u}$, an increasing function with $\varphi(\sigma)=1$. Condition \eqref{eq:deter} reads $\pi(\zeta)\le\varphi(\zeta)$ for every distance $\zeta<\sigma$, where $\pi(\zeta)$ is the probability that $\zeta$ beats $\nu$. By \eqref{eq:dist}, $\mathcal K(x)$ is the set of the distances smaller than $\sigma/3$ and of those of $]\sigma,L]$ (as $L<3\sigma$); let $\omega$ be the mass that $\nu$ gives to the latter.

\emph{Necessity.} The distance $L/3$ beats all the distances of $]\sigma,L]$ and those smaller than $L/9$; so $\nu$ gives the distances smaller than $L/9$ a mass at most $\varphi(L/3)-\omega$. The distance $\sigma/9$ beats all those of $]\sigma/9,\sigma/3[$, which therefore have a mass at most $\varphi(\sigma/9)$. As $\sigma/9<L/9$, the total mass of the distances smaller than $\sigma/3$ satisfies $1-\omega\le\varphi(\sigma/9)+\varphi(L/3)-\omega$, that is
\begin{align}\label{eq:star2}
(c_1-\sigma)\Bigl(\frac1{c_1-L/3}+\frac1{c_1-\sigma/9}\Bigr)\ge1 .
\end{align}
The left-hand side decreases with $\sigma$, exceeds $1$ for $\sigma=L/3$ and vanishes for $\sigma=c_1$. Equality in \eqref{eq:star2} reads $\sigma^2-\bigl(18c_1-\frac83L\bigr)\sigma+9c_1^2=0$; this polynomial is negative at $c_1$, so its smaller root $\bar\sigma$ is the root in $]L/3,c_1[$, and \eqref{eq:star2} means $\sigma\le\bar\sigma$.

\emph{Sufficiency.} For the measure of the statement, the mass of $\nu_h$ is $\varphi(\sigma)-\omega=1-\omega$, and $\omega=\varphi(L/3)$. Let $\zeta<\sigma$.
\begin{itemize}
\item If $\zeta\in[L/3,\sigma[$, then $\zeta$ beats $A$ and the distances smaller than $\zeta/3$: $\pi(\zeta)=\omega+\varphi(\zeta)-\omega=\varphi(\zeta)$.
\item If $\zeta\in[\sigma/3,L/3[$, then $\zeta$ beats neither $A$ nor $\nu_h$, whose distances are at least $L/9>\zeta/3$ and at most $\sigma/3$: $\pi(\zeta)=0$.
\item If $\zeta\in[\sigma/9,\sigma/3[$, then $\pi(\zeta)\le1-\omega\le\varphi(\sigma/9)\le\varphi(\zeta)$ by \eqref{eq:star2}.
\item If $L/27\le\zeta<\sigma/9$, then $\pi(\zeta)\le\varphi(9\zeta)-\omega$; the difference $\varphi(9\zeta)-\varphi(\zeta)$ increases with $\zeta$ and is at most $1-\varphi(\sigma/9)\le\omega$, so $\pi(\zeta)\le\varphi(\zeta)$. If $\zeta<L/27$, $\pi(\zeta)=0$.
\end{itemize}

\emph{Lower bound.} By \eqref{eq:star2}, $\bar\sigma$ increases with $L$, and for $L=c_1$ it equals $\bigl(\frac{23}3-\sqrt{\frac{529}9-9}\bigr)c_1=\frac{23-8\sqrt7}3\,c_1$.
\end{proof}

\vskip 0.5cm

\hskip 0.5cm Hence, in regime R3, every equilibrium is a profile $(\delta_x,\nu)$ of Proposition~\ref{prop:R3}, and such an equilibrium exists iff $E-\bar\sigma\le x\le C_2$ and $x<B$: for $x<E$ by Proposition~\ref{prop:sustain}, and for $x\ge E$ by Corollary~\ref{thm:both-above-E}.

\vskip 0.5cm

\subsubsection{Regime R4: $C_2<E$\label{subsec:R4}}

\hskip 0.5cm Here $c_1\ge c_2>0$ and, since $A\le C_1$, $c_1\le L$. By Proposition~\ref{prop:onepure}(b), in every equilibrium either player~$1$ bids a pure bid and $G_2=0$, or both payoffs are positive. We study the two kinds in turn, and Theorem~\ref{thm:allR4} below shows that there is no other equilibrium.

\paragraph{Pure and semi-pure equilibria.}

\hskip 0.5cm By Proposition~\ref{prop:pure}, there is a pure equilibrium iff $c_1\ge3c_2$ and $L\ge9c_2$ (regime R4b). By Propositions~\ref{prop:onepure}(b) and~\ref{prop:sustain}, there is a semi-pure equilibrium in which player~$1$ bids $x$ iff $3c_2\le E-x\le\bar\sigma$: the condition $x\le3C_2-2E$ reads $E-x\ge3c_2$, and $E-x\le\bar\sigma$ is the condition of Proposition~\ref{prop:sustain}.

\vskip 0.5cm

\hskip 0.5cm In regime R4b, player~$2$ randomises in some of these equilibria iff $c_1>3c_2$. Indeed, let $c_1>3c_2$ and $x=3C_2-2E$, so that $C_1<x<E$ and, since $L\ge9c_2$, $x\ge T(A)$; put $\upsilon=\frac{B-x}{B-C_1}\in\,]0,1[$. The measure $\nu=\upsilon\,\delta_{3x-2E}+(1-\upsilon)\,\delta_B$ is carried by $\mathcal K(x)$, and a bid $x'>x$ does not beat the bid $3x-2E$ (Lemma~\ref{WinningRegion}(i)), so that $(x'-C_1)\,g(x',\nu)\le(B-C_1)(1-\upsilon)=x-C_1$; by Proposition~\ref{prop:onepure}(b), $(\delta_x,\nu)$ is an equilibrium. If $c_1=3c_2$, the only possible bid is $x=C_1=3C_2-2E$, and \eqref{eq:deter} says that every bid $x'>C_1$ loses; as in Step~1 of the proof of Proposition~\ref{prop:onepure}, $\nu$ is then carried by the bids at most $3x-2E$, and since $\nu(\mathcal K(x))=1$, $\nu=\delta_{3x-2E}$: the equilibrium is pure. In regime R4c there is no pure equilibrium, so that player~$2$ randomises in every equilibrium of this kind.

\vskip 0.5cm

\hskip 0.5cm When $L<9c_2$ there is no pure equilibrium (Proposition~\ref{prop:pure}): the pure profile $(x^\dagger,3x^\dagger-2E)$ with $x^\dagger=3C_2-2E$ would require the bid $3x^\dagger-2E=9C_2-8E<A$. If, moreover, player~$1$ is much more efficient ($c_1\ge5c_2$), there is an equilibrium in which player~$1$ still bids $x^\dagger$ with certainty, and player~$2$ mixes between the lowest bid $A$ and a continuous part located just above $C_2$.

\vskip 0.5cm

\begin{theorem}{\textbf{semi-pure equilibrium}\label{thm:semipure}\\}
Let $A<E<B$, $A\le C_1\le C_2<E$, $c_i=E-C_i$, $L=E-A$, and assume $c_1\ge5c_2$ and $L<9c_2$. Put
\begin{align*}
x^\dagger=3C_2-2E=T^{-1}(C_2),\qquad \omega=\frac{x^\dagger-C_1}{T(A)-C_1}.
\end{align*}
Let player~$1$ bid $x^\dagger$ and let player~$2$ use $\mu_2=\omega\,\delta_A+\mu_h$, where $\mu_h$ is atomless, carried by $[C_2,T^2(A)]$, with
\begin{align*}
\mu_h\bigl(\,]y,B]\,\bigr)=\frac{x^\dagger-C_1}{T^{-1}(y)-C_1}-\omega,\qquad y\in[C_2,T^2(A)].
\end{align*}
This is a Nash equilibrium with payoffs $(c_1-3c_2,\,0)$.
\end{theorem}

\vskip 0.5cm

\begin{proof}
\begin{enumerate}
\item\emph{Preliminaries.} Since $c_1\ge3c_2$, $x^\dagger-C_1=c_1-3c_2>0$. Also $T(A)-x^\dagger=3c_2-L/3>0$ because $L<9c_2$, and $T(A)-C_1=c_1-L/3>0$, so $\omega\in\,]0,1[$. Since $L\ge c_1\ge5c_2>3c_2$, $T(A)=E-L/3<E-c_2=C_2$, and since $L<9c_2$, $T^2(A)=E-L/9>E-c_2=C_2$. Moreover
\begin{equation}\label{P4}
(E-C_1)(1-\omega)\le x^\dagger-C_1 .
\end{equation}
Indeed $1-\omega=\frac{3c_2-L/3}{c_1-L/3}$ is decreasing in $L$, hence at most its value at $L=c_1$, namely $\frac{9c_2-c_1}{2c_1}$, and $\frac{9c_2-c_1}{2c_1}\le\frac{c_1-3c_2}{c_1}\iff c_1\ge5c_2$.

\item\emph{$\mu_2$ is a probability measure.} The tail of $\mu_h$ is continuous and decreasing on $[C_2,T^2(A)]$; it equals $1-\omega$ at $y=C_2$ (as $T^{-1}(C_2)=x^\dagger$) and $0$ at $y=T^2(A)$ (as $T^{-1}(T^2(A))=T(A)$). Also $T^2(A)<E$.

\item\emph{Player~2 is best-replying.} By Lemma~\ref{WinningRegion}(i) (applied to the bid $y$ of player~$2$ against $x^\dagger<E$), $y$ beats $x^\dagger$ iff $y\in[A,3x^\dagger-2E[\,\cup\,]x^\dagger,T(x^\dagger)]$. Here $3x^\dagger-2E=9C_2-8E<A$ (because $L<9c_2$), so the first piece is empty, and $T(x^\dagger)=C_2$. Hence every winning bid has margin $\le0$ (a tie at $y=x^\dagger$ gives $\frac12(x^\dagger-C_2)<0$), so player~$2$'s payoff is $\le0$ for any bid. The support of $\mu_2$ consists of $A<x^\dagger$ (a loss) and of bids in $[C_2,T^2(A)]$, which lose except $y=C_2$, a win with margin $0$. All give payoff $0$.

\item\emph{Player~1 is best-replying.} For $y<E$, Lemma~\ref{WinningRegion}(i) says that a bid $x$ beats $y$ iff $y>T(x)$ or $T^{-1}(x)\le y<x$, and a bid $x\ge E$ beats no $y<E$. Let $V(x)$ be the probability that $x$ beats $\mu_2$ (ties have probability $0$: $\mu_h$ is atomless and $x\ne A$ below). Note that $x$ beats the atom $A$ iff $x\in\,]A,T(A)]$.
\begin{itemize}
\item $x<x^\dagger$: payoff $\le x-C_1<x^\dagger-C_1$.
\item $x\in[x^\dagger,T(A)]$: $x\le T(A)<C_2$, so $[T^{-1}(x),x[$ carries no mass of $\mu_h$, and $T(x)\in[C_2,T^2(A)]$. Hence $V(x)=\omega+\Bigl(\frac{x^\dagger-C_1}{x-C_1}-\omega\Bigr)=\frac{x^\dagger-C_1}{x-C_1}$ and the payoff is exactly $x^\dagger-C_1$.
\item $x\in\,]T(A),C_2]$: $x$ does not beat $A$, $T(x)>T^2(A)$, and $[T^{-1}(x),x[$ lies below $C_2$, so $V(x)=0$.
\item $x\in\,]C_2,E[$: $x$ does not beat $A$, and $T(x)>T(C_2)>T^2(A)$, so $V(x)\le\mu_h$-mass $=1-\omega$. By \eqref{P4} the payoff is $\le(E-C_1)(1-\omega)\le x^\dagger-C_1$.
\item $x\ge E$: $V(x)=0$.
\end{itemize}
So $x^\dagger$ is a best reply for player~$1$, with payoff $x^\dagger-C_1=c_1-3c_2$.
\end{enumerate}
\end{proof}

\vskip 0.5cm

\hskip 0.5cm Theorem~\ref{thm:semipure} is the case $\sigma=3c_2$ of Proposition~\ref{prop:sustain}, whose measure is the same; the condition $c_1\ge5c_2$ gives $\bar\sigma\ge0.611\,c_1>3c_2$. We keep its direct proof because Proposition~\ref{prop:ratio} uses it, with $3$ replaced by another ratio.

\vskip 0.5cm

\paragraph{Winning probability in the distance variable.}

\hskip 0.5cm A bid $x<E$ is described by its \emph{distance} $\zeta=E-x>0$; its margin for player $i$ is $x-C_i=c_i-\zeta$. For a random bid $Y$ with $\mathbb P(Y<E)=1$ and no atom write $\Theta(\zeta)=\mathbb P(E-Y\le \zeta)$ for the cdf of the distance, a continuous cdf.

\vskip 0.5cm

\begin{lemma}{\ \label{lem:win}}\\
Let $Y$ be as above. A bid at distance $\zeta>0$ wins with probability
\begin{align*}
\pi(\zeta)=\Theta(3\zeta)-\Theta(\zeta)+\Theta(\zeta/3),
\end{align*}
and a bid $x\ge E$ wins with probability $0$. Hence a bid at distance $\zeta\in\,]0,c_i[$ gives player~$i$ the payoff $\Pi_i(\zeta)=(c_i-\zeta)\pi(\zeta)$, a bid at distance $\zeta\ge c_i$ gives at most $0$, and a bid $x\ge E$ gives $0$.
\end{lemma}

\vskip 0.5cm

\begin{proof}
By Lemma~\ref{WinningRegion}(i), $x$ beats $y<E$ iff $y>T(x)$ or $3x-2E\le y<x$. With $x=E-\zeta$ and $y=E-d$: $y>T(x)\iff d<\zeta/3$, and $3x-2E\le y<x\iff \zeta<d\le3\zeta$. Ties have probability $0$. A bid $x\ge E$ beats no $y<E$ by Lemma~\ref{WinningRegion}(iii).
\end{proof}

\vskip 0.5cm

\paragraph{CDF recurrence and the three-point structure.}

\hskip 0.5cm This paragraph is a derivation of the formulas used below; the theorems that follow are proved directly, so nothing here is used logically.\\

Let the opponent play an atomless bid cdf $F$ with $F(E^-)=1$. By Lemma~\ref{WinningRegion}(i), a bid $x<E$ wins iff $y>T(x)$ or $T^{-1}(x)\le y<x$, so
\begin{align*}
\pi(x)=1-F(T(x))+F(x)-F(T^{-1}(x)).
\end{align*}

If $x$ belongs to the support of a player with cost $C$ and equilibrium payoff $v>0$, indifference means $(x-C)\pi(x)=v$, i.e.
\begin{equation}\label{eq:indiff}
1-F(T(x))+F(x)-F(T^{-1}(x))=\frac{v}{x-C}.
\end{equation}

Fix a bid $x_0$ and put $x_j=T^j(x_0)$ (each step divides the distance to $E$ by $3$), $F_j=F(x_j)$, $\eta_j=\frac{v}{x_j-C}$. Since $T(x_j)=x_{j+1}$ and $T^{-1}(x_j)=x_{j-1}$, equation~\eqref{eq:indiff} at $x=x_j$ is exactly the recurrence
\begin{equation}\label{eq:R}
1-F_{j+1}+F_j-F_{j-1}=\eta_j .
\end{equation}

Suppose the support of $F$ is an interval $[K,\bar K]$ such that the orbit of every point of $[K,T(K)[$ meets the support in exactly three points $x_0,x_1,x_2$ (this holds iff $\bar K=T^3(K)$ up to the first point). Then $T^{-1}(x_0)<K$ and $T(x_2)\ge T^{3}(K)$ give the boundary conditions $F_{-1}=0$ and $F_3=1$, and \eqref{eq:R} for $j=0,1,2$ reads
\begin{align*}
1-F_1+F_0=\eta_0,\qquad 1-F_2+F_1-F_0=\eta_1,\qquad F_2-F_1=\eta_2 .
\end{align*}

The solution is
\begin{equation}\label{eq:sol3}
F_0=1-\eta_1-\eta_2,\qquad F_1=2-\eta_0-\eta_1-\eta_2,\qquad F_2=2-\eta_0-\eta_1 .
\end{equation}

Hence on $[K,T(K)[$ (where $x$ is the \emph{first} point of its orbit) $F(x)=1-\frac{v}{T(x)-C}-\frac{v}{T^2(x)-C}$; on the next band ($x$ is the \emph{second} point, with $T^{-1}(x)$ the first) $F(x)=2-\frac{v}{T^{-1}(x)-C}-\frac{v}{x-C}-\frac{v}{T(x)-C}$; on the last band $F(x)=2-\frac{v}{T^{-2}(x)-C}-\frac{v}{T^{-1}(x)-C}$. These are the three pieces of the equal-cost equilibrium of the next Corollary~\ref{cor:equal}.\\

The constants are fixed by the boundary conditions. Writing $m$ for the distance of the last support point $\bar K$ (so $E-K=27m$), $F(K)=0$ gives $h(3m)+h(9m)=1$ where $h(u)=\frac{v}{c-u}$ (this is (I1) below), and continuity of $F$ at the breakpoints gives $h(27m)=h(m)+h(3m)$, in which $v$ cancels and which is exactly \eqref{eq:tstar} for $t=27m/c$. This is where $t^\star$ comes from. For unequal costs each player has his own margin $c_i$, value $v_i$ and support $[E-27m_i,E-m_i]$, and \eqref{eq:R} is written for each player with the opponent's cdf; the two supports interlace, which produces the extra breakpoints $3m_i,9m_i$ below. Here three-point orbits are a constructive ansatz, and the equilibria are verified directly in the proofs; Theorem~\ref{thm:allR4} shows that there is no other possibility.

\vskip 0.5cm

\paragraph{The mixed equilibrium.}

\hskip 0.5cm Assume
\begin{equation}\tag{H}\label{eq:H}
c_1<\frac3{t^\star}\,c_2\qquad\Bigl(\tfrac3{t^\star}\approx5.775\Bigr).
\end{equation}

Define
\begin{gather*}
m_1=\frac{t^\star c_1}{27},\qquad v_2=\Bigl(\frac1{c_2-3m_1}+\frac1{c_2-9m_1}\Bigr)^{-1},\\
\Lambda(m)=\frac1{c_2-9m}+\frac1{c_2-27m}-\frac1{c_2-m},\qquad h_i(u)=\frac{v_i}{c_i-u}\ \ (i=1,2),
\end{gather*}
let $m_2$ be the root of $\Lambda(m)=\frac1{v_2}$ in $]0,c_2/27[$, and put
\begin{align*}
v_1&=\Bigl(\frac1{c_1-3m_2}+\frac1{c_1-9m_2}\Bigr)^{-1}.
\end{align*}

\vskip 0.5cm

\begin{lemma}{\ \label{lem:order}}\\
Under \eqref{eq:H}, $m_2$ exists and is unique, and
\begin{align*}
0<m_2\le m_1<3m_2,\qquad 27m_2<c_2,\qquad 9m_1<c_2,
\end{align*}
with $m_2=m_1$ iff $c_2=c_1$. Moreover
\begin{align}
h_2(3m_1)+h_2(9m_1)&=1, \tag{I1}\\
h_2(9m_2)+h_2(27m_2)-h_2(m_2)&=1, \tag{I2}\\
h_1(3m_2)+h_1(9m_2)&=1, \tag{I3}\\
h_1(27m_1)&=h_1(m_1)+h_1(3m_1). \tag{I4}
\end{align}
\end{lemma}

\vskip 0.5cm

\begin{proof}
\eqref{eq:H} means $9m_1=t^\star c_1/3<c_2$, so $v_2>0$ is well defined. Now $\Lambda'(m)=\frac9{(c_2-9m)^2}+\frac{27}{(c_2-27m)^2}-\frac1{(c_2-m)^2}>0$, $\Lambda(0)=1/c_2<1/v_2$ and $\Lambda\to+\infty$ at $c_2/27$, so $m_2$ exists and is unique. (I1) is the definition of $v_2$, (I2) that of $m_2$, (I3) that of $v_1$, and (I4) is \eqref{eq:tstar} with $t=27m_1/c_1$ (multiply \eqref{eq:tstar} by $1/c_1$).

\begin{enumerate}
\item\emph{$m_1<3m_2$:} $\Lambda(m_1/3)=\frac1{v_2}-\frac1{c_2-m_1/3}<\frac1{v_2}=\Lambda(m_2)$ and $m_1/3<c_2/27$, hence $m_1/3<m_2$.

\item\emph{$m_2\le m_1$:} If $27m_1\ge c_2$ then $m_2<c_2/27\le m_1$. Otherwise $\Lambda(m_1)-\frac1{v_2}=D(c_2)$ with $D(c)=\frac1{c-27m_1}-\frac1{c-m_1}-\frac1{c-3m_1}$. By \eqref{eq:tstar}, $D(c_1)=0$. On $]27m_1,c_1]$, with $X=c-27m_1\le27m_1(1/t^\star-1)<25m_1$, we have $X+24m_1\ge\sqrt2X$, hence $\frac1{(X+24m_1)^2}+\frac1{(X+26m_1)^2}<\frac1{X^2}$, i.e.\ $D'(c)<0$. So $D(c_2)\ge D(c_1)=0$ (strictly if $c_2<c_1$), that is $\Lambda(m_1)\ge\Lambda(m_2)$ and $m_1\ge m_2$.

\end{enumerate}
\end{proof}

\vskip 0.5cm

Define the distance cdfs ($\Theta_i=0$ below the first piece, $\Theta_i=1$ after the last):
\begin{align*}
\Theta_1(\zeta)&=\begin{cases}
h_2(3\zeta)+h_2(9\zeta)-1,& \zeta\in[m_1,3m_2[,\\
h_2(\zeta/3),& \zeta\in[3m_2,3m_1[,\\
h_2(\zeta/3)+h_2(\zeta)+h_2(3\zeta)-1,& \zeta\in[3m_1,9m_2[,\\
h_2(\zeta/9)+h_2(\zeta/3),& \zeta\in[9m_2,27m_1],
\end{cases}\\[4pt]
\Theta_2(\zeta)&=\begin{cases}
h_1(3\zeta)+h_1(9\zeta)-1,& \zeta\in[m_2,3m_1[,\\
h_1(\zeta/3)+h_1(\zeta)+h_1(3\zeta)-1,& \zeta\in[3m_1,9m_2[,\\
h_1(3\zeta),& \zeta\in[9m_2,9m_1[,\\
h_1(\zeta/9)+h_1(\zeta/3),& \zeta\in[9m_1,27m_2].
\end{cases}
\end{align*}
The breakpoints are ordered thanks to $m_2\le m_1<3m_2$.

\vskip 0.5cm

\begin{theorem}{\textbf{mixed equilibrium}\label{thm:mixed-costs}\\}
Assume $A\le C_1\le C_2<E$, $B\ge E$ and \eqref{eq:H}. Let player~$1$ bid $E-\xi_1$ and player~$2$ bid $E-\xi_2$, where $\xi_1\sim \Theta_1$ and $\xi_2\sim \Theta_2$ are independent. Then $\Theta_1,\Theta_2$ are continuous cdfs with supports $[m_1,27m_1]$ and $[m_2,27m_2]$ (bids in $[E-27m_i,E-m_i]\subset\,]C_i,E[\,\subset[A,B]$), and this profile is a Nash equilibrium of the game with costs, with payoffs $(v_1,v_2)$.
\end{theorem}

\vskip 0.5cm

\begin{proof}
\begin{itemize}
\item\emph{Step 0: feasibility.} $E-27m_1=E-t^\star c_1>E-c_1=C_1\ge A$, and $27m_2<c_2$ gives $E-27m_2>C_2$.

\item\emph{Step 1: $\Theta_1,\Theta_2$ are cdfs.} All arguments of $h_2$ (resp.\ $h_1$) that occur are smaller than $c_2$ (resp.\ $c_1$) by Lemma~\ref{lem:order} and $27m_1=t^\star c_1<c_1$, and each piece is increasing. Continuity at the breakpoints follows from (I1)--(I4). For $\Theta_1$: at $m_1$ the first piece vanishes by (I1); at $3m_2$ and $9m_2$ by (I2); at $3m_1$ by (I1); and $\Theta_1(27m_1)=h_2(3m_1)+h_2(9m_1)=1$ by (I1). For $\Theta_2$: at $m_2$ the first piece vanishes by (I3); at $3m_1$ and $9m_1$ by (I4); at $9m_2$ by (I3); and $\Theta_2(27m_2)=1$ by (I3).

\item\emph{Step 2: indifference on the supports.} By Lemma~\ref{lem:win}, a bid of player~$2$ at distance $\zeta$ has payoff $(c_2-\zeta)\pi_2(\zeta)$ with $\pi_2(\zeta)=\Theta_1(3\zeta)-\Theta_1(\zeta)+\Theta_1(\zeta/3)$. Substituting the pieces band by band one finds $\pi_2(\zeta)=h_2(\zeta)$, i.e.\ the payoff is $v_2$ on $[m_2,27m_2]$:
\begin{center}\footnotesize
\resizebox{\textwidth}{!}{%
\begin{tabular}{lccc}
band of $\zeta$ & $\Theta_1(\zeta/3)$ & $\Theta_1(\zeta)$ & $\Theta_1(3\zeta)$\\\hline
$[m_2,m_1[$ & $0$ & $0$ & $h_2(\zeta)$\\
$[m_1,3m_2[$ & $0$ & $h_2(3\zeta)+h_2(9\zeta)-1$ & $h_2(\zeta)+h_2(3\zeta)+h_2(9\zeta)-1$\\
$[3m_2,3m_1[$ & $0$ & $h_2(\zeta/3)$ & $h_2(\zeta/3)+h_2(\zeta)$\\
$[3m_1,9m_2[$ & $h_2(\zeta)+h_2(3\zeta)-1$ & $h_2(\zeta/3)+h_2(\zeta)+h_2(3\zeta)-1$ & $h_2(\zeta/3)+h_2(\zeta)$\\
$[9m_2,9m_1[$ & $h_2(\zeta/9)$ & $h_2(\zeta/9)+h_2(\zeta/3)$ & $h_2(\zeta/3)+h_2(\zeta)$\\
$[9m_1,27m_2]$ & $h_2(\zeta/9)+h_2(\zeta/3)+h_2(\zeta)-1$ & $h_2(\zeta/9)+h_2(\zeta/3)$ & $1$
\end{tabular}}
\end{center}

Similarly $\pi_1(\zeta)=\Theta_2(3\zeta)-\Theta_2(\zeta)+\Theta_2(\zeta/3)=h_1(\zeta)$ on $[m_1,27m_1]$:
\begin{center}\footnotesize
\resizebox{\textwidth}{!}{%
\begin{tabular}{lccc}
band of $\zeta$ & $\Theta_2(\zeta/3)$ & $\Theta_2(\zeta)$ & $\Theta_2(3\zeta)$\\\hline
$[m_1,3m_2[$ & $0$ & $h_1(3\zeta)+h_1(9\zeta)-1$ & $h_1(\zeta)+h_1(3\zeta)+h_1(9\zeta)-1$\\
$[3m_2,3m_1[$ & $h_1(\zeta)+h_1(3\zeta)-1$ & $h_1(3\zeta)+h_1(9\zeta)-1$ & $h_1(9\zeta)$\\
$[3m_1,9m_2[$ & $h_1(\zeta)+h_1(3\zeta)-1$ & $h_1(\zeta/3)+h_1(\zeta)+h_1(3\zeta)-1$ & $h_1(\zeta/3)+h_1(\zeta)$\\
$[9m_2,9m_1[$ & $h_1(\zeta)+h_1(3\zeta)-1$ & $h_1(3\zeta)$ & $1$\\
$[9m_1,27m_2]$ & $h_1(\zeta/9)+h_1(\zeta/3)+h_1(\zeta)-1$ & $h_1(\zeta/9)+h_1(\zeta/3)$ & $1$\\
$]27m_2,27m_1]$ & $h_1(\zeta)$ & $1$ & $1$
\end{tabular}}
\end{center}
(For $\Theta_2(\zeta/3)$ in the last row use continuity at $\zeta/3=9m_1$, i.e.\ (I4).)

\item\emph{Step 3: no profitable deviation of player~2.} By Lemma~\ref{lem:win} it suffices to consider $\Pi_2(\zeta)=(c_2-\zeta)\pi_2(\zeta)$ for $0<\zeta<c_2$, which is continuous.
\begin{itemize}
\item $\zeta<m_1/3$: $\pi_2=0$.
\item $m_1/3\le \zeta<m_2$: $\pi_2(\zeta)=\Theta_1(3\zeta)=h_2(9\zeta)+h_2(27\zeta)-1$. Put $u=3\zeta\in[m_1,3m_2[$ and $\varphi(\zeta)=(c_2-\zeta)\Theta_1(u)$. Then $\varphi'=(3c_2-u)\Theta_1'(u)-\Theta_1(u)$. As $\Theta_1$ is convex on $[m_1,3m_2[$ with $\Theta_1(m_1)=0$, $\Theta_1(u)\le(u-m_1)\Theta_1'(u)$, so
\begin{align*}
\varphi'\ge(3c_2-2u+m_1)\Theta_1'(u)>0
\end{align*}
because $u<3m_2<c_2/9$. Hence $\Pi_2$ increases up to $\Pi_2(m_2)=v_2$.
\item $27m_2<\zeta\le27m_1$: $\Theta_1(3\zeta)=1$ (since $m_1<3m_2$), $\Theta_1(\zeta)=h_2(\zeta/9)+h_2(\zeta/3)$ and $\Theta_1(\zeta/3)=h_2(\zeta/27)+h_2(\zeta/9)$, so $\pi_2=1-h_2(\zeta/3)+h_2(\zeta/27)\ge0$ and
\begin{align*}
\Pi_2'=-\pi_2+(c_2-\zeta)\Bigl[-\tfrac13h_2'(\zeta/3)+\tfrac1{27}h_2'(\zeta/27)\Bigr]<0
\end{align*}
because $h_2'$ is increasing. Since $\Pi_2(27m_2)=v_2$, $\Pi_2\le v_2$.
\item $27m_1<\zeta\le81m_1$: $\pi_2=h_2(\zeta/27)+h_2(\zeta/9)$, so
\begin{align*}
\Pi_2=v_2\sum_{k\in\{27,9\}}\frac{c_2-\zeta}{c_2-\zeta/k}
\end{align*}
is decreasing in $\zeta$ and equal to the previous expression at $\zeta=27m_1$ by (I1); hence $\le v_2$.
\item $\zeta>81m_1$: $\pi_2=1$ and $\Pi_2=c_2-\zeta<c_2-3t^\star c_1\le c_2(1-3t^\star)<0$.
\end{itemize}

\item\emph{Step 4: no profitable deviation of player~1.}
\begin{itemize}
\item $\zeta<m_2/3$: $\pi_1=0$.
\item $m_2/3\le \zeta<m_2$: $\pi_1=\Theta_2(3\zeta)$ with $3\zeta\in[m_2,3m_2[$ in the first (convex) piece of $\Theta_2$, which vanishes at $m_2$; the argument of Step~3 shows $\Pi_1$ increasing.
\item $m_2\le \zeta<m_1$: $\pi_1(\zeta)=h_1(27\zeta)-h_1(3\zeta)$ and $\Pi_1=\psi(\zeta)=(c_1-\zeta)[h_1(27\zeta)-h_1(3\zeta)]=\frac{24\,v_1\,\zeta\,(c_1-\zeta)}{(c_1-27\zeta)(c_1-3\zeta)}$. Since $\zeta<c_1/27$,
\begin{align*}
\frac{\psi'(\zeta)}{\psi(\zeta)}=\frac{1}{\zeta}-\frac{1}{c_1-\zeta}+\frac{27}{c_1-27\zeta}+\frac{3}{c_1-3\zeta}>0,
\end{align*}
so $\psi$ is increasing, and as $\psi(m_1)=v_1$, $\Pi_1\le v_1$.
\item $27m_1<\zeta\le81m_2$: $\pi_1=h_1(\zeta/27)+h_1(\zeta/9)$ and, as in Step~3, $\Pi_1$ is decreasing with $\Pi_1(27m_1)=v_1$ by (I4); for $\zeta>81m_2$, $\pi_1=1$ and $\Pi_1=c_1-\zeta$ keeps decreasing.
\end{itemize}
Finally bids $x\ge E$ yield $0<v_i$ and bids at distance $\zeta\ge c_i$ yield $\le0$.
\end{itemize}
\end{proof}

\vskip 0.5cm

\begin{corollary}{\textbf{equal costs}\label{cor:equal}\\}
Let $C_1=C_2=C<E$, $c=E-C$, $v=\beta c$ with $\beta=\frac{16+148\sqrt{39}}{2135}\approx0.4404$, and $x_0=E-t^\star c$, $x_1=E-\frac{t^\star c}3$, $x_2=E-\frac{t^\star c}9$, $x_3=E-\frac{t^\star c}{27}$. Both players using the bid cdf
\begin{align*}
F(x)=\begin{cases}
0,& x<x_0,\\[2pt]
1-\dfrac{v}{T(x)-C}-\dfrac{v}{T^2(x)-C},& x\in[x_0,x_1[,\\[8pt]
2-\dfrac{v}{T^{-1}(x)-C}-\dfrac{v}{x-C}-\dfrac{v}{T(x)-C},& x\in[x_1,x_2[,\\[8pt]
2-\dfrac{v}{T^{-2}(x)-C}-\dfrac{v}{T^{-1}(x)-C},& x\in[x_2,x_3],\\[8pt]
1,& x>x_3,
\end{cases}
\end{align*}
is a symmetric Nash equilibrium with payoff $v$. These are the pieces \eqref{eq:sol3}. The probabilities of the three intervals $[x_0,x_1[$, $[x_1,x_2[$, $[x_2,x_3]$ are $\frac{32}{61}-\frac{56\sqrt{39}}{793}\approx0.0836$, $\frac{41}{61}-\frac{2\sqrt{39}}{61}\approx0.4674$ and $-\frac{12}{61}+\frac{82\sqrt{39}}{793}\approx0.4490$.
\end{corollary}

\vskip 0.5cm

\begin{proof}
Take $c_1=c_2=c$ in Theorem~\ref{thm:mixed-costs}: then $m_1=m_2=m=t^\star c/27$, $\Theta_1=\Theta_2=\Theta$ and $F(x)=1-\Theta(E-x)$, using $c-\zeta/3^k=T^k(x)-C$.
\end{proof}

\vskip 0.5cm

\begin{remark}{\textbf{numerical example}\\}
For $E=1$, $C_1=0.4$, $C_2=0.5$: $m_2=0.009868$, $m_1=0.011543$, $v_2=0.21398$, $v_1=0.26958$; the bid supports are $[0.7336,0.9901]$ for player~$2$ and $[0.6883,0.9885]$ for player~$1$. For $C_1=C_2=0.5$, $v\approx0.2202$ and the support is $[0.7403,0.9904]$.
\end{remark}

\vskip 0.5cm

\paragraph{All the equilibria.}

\begin{theorem}{\textbf{all the equilibria in regime R4}\label{thm:allR4}\\}
Let $A\le C_1\le C_2<E$.
\begin{enumerate}
\item[(a)] There is an equilibrium in which player~$1$ bids the pure bid $x$ if and only if $3c_2\le E-x\le\bar\sigma$. The payoffs are then $(x-C_1,0)$, and the bids of player~$2$ are described in Proposition~\ref{prop:onepure}(b).
\item[(b)] There is an equilibrium in which both payoffs are positive if and only if $c_1<\frac3{t^\star}c_2$. It is then unique, and it is the mixed equilibrium of Theorem~\ref{thm:mixed-costs}.
\end{enumerate}
There is no other equilibrium. In particular, the equilibrium is unique if and only if $\bar\sigma<3c_2$, for instance if $c_1<3c_2$ (regime R4a), and therefore when the costs are equal.
\end{theorem}

\vskip 0.5cm

\begin{proof}
Part (a) follows from Propositions~\ref{prop:onepure}(b) and~\ref{prop:sustain}, and every other equilibrium has $G_1,G_2>0$. The mixed equilibrium exists if $c_1<\frac3{t^\star}c_2$ (Theorem~\ref{thm:mixed-costs}). If $\bar\sigma\le3c_2$, then $\frac{23-8\sqrt7}3c_1\le3c_2$, so $c_1<5c_2<\frac3{t^\star}c_2$ and the mixed equilibrium exists; it is the only one if $\bar\sigma<3c_2$, and there is also an equilibrium (a) if $\bar\sigma=3c_2$. If $\bar\sigma>3c_2$, there are infinitely many equilibria (a). It remains to prove that an equilibrium with $V_1=G_1>0$ and $V_2=G_2>0$ is that of Theorem~\ref{thm:mixed-costs}. In what follows, $i\in\{1,2\}$ and $j$ is the other player.

\emph{Step 1: the distances are positive and have no atom.} Every bid which is played wins with positive probability and with a positive margin, so the distances of player~$i$ are smaller than $c_i$. By Lemma~\ref{lem:upper}, no bid exceeds $E$. The bid $E$ then wins only in case of a tie; if both players play it with positive probability, a bid slightly smaller than $E$ at least doubles the probability of winning, a contradiction. So the distances are positive. As $\zeta\to0$, a distance $\zeta$ wins with probability at most the $\mu_j$-mass of $]0,3\zeta]$, which tends to $0$; so the distances which are played are bounded below by a positive number.

Let $p_i(\zeta)$ be the probability that player~$i$ plays the distance $\zeta$. If $p_i(z)>0$, comparing the payoff of $z$ with its limits at $z-\varepsilon$ and $z+\varepsilon$ gives, by \eqref{eq:dist},
\begin{align}\label{eq:atoms}
p_j(3z)\ge\tfrac12\,p_j(z)\ge p_j(z/3).
\end{align}
If $z$ is an atom of both players, so is $3z$, then $9z$, and so on, which is impossible since the distances are bounded. So there is no common atom, and if $z$ is an atom of $i$, then $p_j(z)=p_j(z/3)=0$; also $p_j(3z)=0$, since otherwise \eqref{eq:atoms} at the atom $3z$ of $j$ gives $p_i(3z)\ge2p_i(z)>0$, a common atom. Suppose that player~$1$ has an atom $z_0$, and put $z_k=3^kz_0$, $p_k=p_1(z_k)$, $\rho_k=p_{k+1}+p_{k-1}-p_k$, for $k\in\mathbb Z$; finitely many $p_k$ are positive. By \eqref{eq:dist}, the winning probability of player~$2$ jumps by $\rho_k$ when his distance crosses $z_k$ upwards. If $\rho_k>0$, player~$2$ does not bid at distances slightly smaller than $z_k$, because distances slightly larger give more (or, if $z_k\ge c_2$, because his margin would be too small). For $\lambda<1$, outside a countable set, player~$2$ has no atom at the points $\lambda z_k$; let $q_k$ be the $\mu_2$-mass of the distances of $]\lambda z_k,z_k[$. If $p_k>0$, replacing $z_k$ by $\lambda z_k$ changes the winning probability of player~$1$ by $q_k-q_{k+1}-q_{k-1}$, by \eqref{eq:dist}; this is negative, because the margin increases and $V_1>0$. Therefore
\begin{align*}
0>\sum_kp_k\bigl(q_k-q_{k+1}-q_{k-1}\bigr)=-\sum_k\rho_kq_k ,
\end{align*}
whereas $q_k=0$ whenever $\rho_k>0$ and $\lambda$ is close to $1$: a contradiction. By symmetry, no player has an atom.

\emph{Step 2: relations on the supports.} Let $\Theta_i$ be the (continuous) cdf of the distance of player~$i$, $S_i$ its support, $m_i=\min S_i>0$ and $M_i=\max S_i$; $M_i<c_i$ because the payoff tends to $0$ at $c_i$. By Lemma~\ref{lem:win}, a distance $\zeta>0$ of player~$i$ wins with probability $\pi_i(\zeta)=\Theta_j(3\zeta)-\Theta_j(\zeta)+\Theta_j(\zeta/3)$. With $h_i(\zeta)=\frac{V_i}{c_i-\zeta}$, the function $s_i=h_i-\pi_i$ is nonnegative on $]0,c_i[$ and vanishes on $S_i$. Since $\pi_i(\zeta)+\pi_i(3\zeta)=\Theta_j(9\zeta)+\Theta_j(\zeta/3)$ and $h_i$ is increasing, we get:
\begin{enumerate}
\item[(P1)] if $z\in S_i$, then $3z\in S_j$ or $z/3\in S_j$;
\item[(P2)] if $z\in S_i$ and $3z\in S_i$, then $9z\in S_j$ or $z/3\in S_j$.
\end{enumerate}
Indeed, for $d<z$ close to $z$, $\pi_i(d)\le h_i(d)<h_i(z)=\pi_i(z)$, so $\Theta_j$ increases on $]3d,3z]$ or on $]d/3,z/3]$; the proof of (P2) is the same with the sum. Moreover $s_i$ is continuous and has bounded variation on the compact subsets of $]0,c_i[$, and the variation of such a function does not charge its zero set. Hence, as measures on $S_i$,
\begin{align}\label{eq:measure}
d\Theta_j(3\zeta)-d\Theta_j(\zeta)+d\Theta_j(\zeta/3)=h_i'(\zeta)\,d\zeta .
\end{align}

\emph{$\Theta_1$ and $\Theta_2$ are absolutely continuous.} Suppose that $\Theta_1$ has a singular part, and let $p_k\ge0$ be its density at $3^kz$ along the orbits $\{3^kz:k\in\mathbb Z\}$. For almost every orbit charged by this part, \eqref{eq:measure} gives $p_{k+1}-p_k+p_{k-1}=0$ whenever $3^kz\in S_2$. Let $K$ be the largest index with $p_K>0$; then $3^Kz\in S_1$. If $3^{K+1}z\in S_2$, the relation at $K+1$ gives $p_K=0$, a contradiction. So $3^{K-1}z\in S_2$ by (P1), and $p_{K-1}=p_K+p_{K-2}>0$. Then $3^{K-1}z$ and $3^Kz$ belong to $S_1$, and (P2) gives $3^{K-2}z\in S_2$, so $p_{K-2}=p_{K-1}+p_{K-3}$. Adding the two relations, $p_K+p_{K-3}=0$, a contradiction. The same holds for $\Theta_2$.

\emph{Notation for the next steps.} For almost every $\zeta$, let
\begin{align*}
p_k=3^k\zeta\,\Theta_i'(3^k\zeta),\quad q_k=3^k\zeta\,\Theta_j'(3^k\zeta),\quad e_k=3^k\zeta\,h_i'(3^k\zeta),\quad e_k'=3^k\zeta\,h_j'(3^k\zeta).
\end{align*}
As $h_i'$ and $h_j'$ are increasing, $e_{k+1}>3e_k>0$ and $e'_{k+1}>3e'_k>0$ as long as they are defined. By \eqref{eq:measure}, for almost every $\zeta$ and every $k$,
\begin{align}
3^k\zeta\in S_i&\ \Longrightarrow\ q_{k+1}-q_k+q_{k-1}=e_k,\tag{R$_i$}\label{eq:Ri}\\
3^k\zeta\in S_j&\ \Longrightarrow\ p_{k+1}-p_k+p_{k-1}=e'_k,\tag{R$_j$}\label{eq:Rj}
\end{align}
where $p_k>0$ implies $3^k\zeta\in S_i$, and $q_k>0$ implies $3^k\zeta\in S_j$. Finally $\zeta s_i'(\zeta)=e_0-q_1+q_0-q_{-1}$ for almost every $\zeta\in\,]0,c_i[$.

\emph{Step 3: two bounds.}
\begin{enumerate}
\item[(L1)] If $p_{k+1}=0$, then $q_k\le e_{k-1}+e_{k-2}<e_{k+1}$.
\item[(L2)] If $p_{k-1}=0$ and $3^{k+2}\zeta<c_i$, then $q_k\le e_{k+1}+e_{k+2}$.
\end{enumerate}
For (L1), let $q_k>0$. By \eqref{eq:Rj} at $k$, $p_{k-1}=p_k+e'_k>0$, so \eqref{eq:Ri} at $k-1$ gives $q_k-q_{k-1}+q_{k-2}=e_{k-1}$. If $q_{k-1}=0$, then $q_k\le e_{k-1}$. If $q_{k-1}>0$, adding \eqref{eq:Rj} at $k$ and $k-1$ gives $p_{k-2}=e'_k+e'_{k-1}>0$, and adding \eqref{eq:Ri} at $k-1$ and $k-2$ gives $q_k+q_{k-3}=e_{k-1}+e_{k-2}$. The proof of (L2) is the same, with the indices reversed.

\emph{Step 4: $[M_i/27,M_i]\subset S_i$.} We show that for almost every $\zeta\in\,]M_i/27,M_i[$ with $p_0=0$ we have $s_i'(\zeta)>0$. As $s_i\ge0$, $s_i(M_i)=0$ and $s_i'=0$ almost everywhere on $S_i$, it follows that $s_i$ is nondecreasing, hence zero, on this interval, so that $p_0>0$ almost everywhere on it. By (L1), $p_0=0$ gives $q_{-1}<e_0$.
\begin{itemize}
\item Let $\zeta\in\,]M_i/9,M_i[$. Then $p_2=0$. If $q_1>0$, \eqref{eq:Rj} at $1$ gives $p_2=p_1+e'_1>0$, a contradiction. So $q_1=0$ and $\zeta s_i'(\zeta)\ge e_0-q_{-1}>0$. Hence $[M_i/9,M_i]\subset S_i$.
\item Let $\zeta\in\,]M_i/27,M_i/9[$. Then $p_3=0$, and $p_1,p_2>0$ by the first point. If $q_1=0$, we conclude as before. If $q_1>0$, \eqref{eq:Rj} at $1$ gives $p_2=p_1+e'_1$. If moreover $q_2>0$, \eqref{eq:Rj} at $2$ gives $p_1=p_2+e'_2$, a contradiction. So $q_2=0$, \eqref{eq:Ri} at $1$ gives $q_0=q_1+e_1$, and $\zeta s_i'(\zeta)=e_0+e_1-q_{-1}>0$.
\end{itemize}

\emph{Step 5: $S_i=[M_i/27,M_i]$.} Let first $i$ be a player with $m_i=\min(m_1,m_2)$. By Step~4, $27m_i\le M_i<c_i$. For $\zeta\in[m_i,3m_i[$ we have $p_{-1}=0$, and (L2) with $k=0$ gives, after integration of $q_0/\zeta=\Theta_j'(\zeta)$,
\begin{align*}
h_i(m_i)=\pi_i(m_i)=\Theta_j(3m_i)&\le\bigl(h_i(9m_i)-h_i(3m_i)\bigr)+\bigl(h_i(27m_i)-h_i(9m_i)\bigr)\\&=h_i(27m_i)-h_i(3m_i).
\end{align*}
With $t=27m_i/c_i<1$, this reads $\frac1{1-t}\ge\frac1{1-t/9}+\frac1{1-t/27}$, that is $t\ge t^\star$. As $t^\star>\frac12$, $M_i<c_i<54\,m_i$. On the other hand, by (P1) applied to the larger of $M_1,M_2$, we have $\min(M_1,M_2)\ge\frac13\max(M_1,M_2)$.

Consider now almost any orbit and, for each player, the largest index with a positive density; by Step~4 it corresponds to the point of $]M_i/3,M_i]$, and the densities are positive at the three largest indices. These two largest indices differ by at most $1$. Suppose that some density is positive below these three indices.
\begin{itemize}
\item \emph{Same largest index $K$.} Then \eqref{eq:Rj} at $K$ and $K-1$ gives $p_{K-2}=e'_K+e'_{K-1}$, and at $K-1$ and $K-2$ gives $p_K+p_{K-3}=e'_{K-1}+e'_{K-2}$; similarly for $q$ with $e$. If $p_{K-3}>0$, \eqref{eq:Ri} at $K-3$ gives $q_{K-3}\ge q_{K-2}-e_{K-3}=e_K+e_{K-1}-e_{K-3}>e_{K-1}+e_{K-2}$, a contradiction. So $p_{K-3}=0$, and $q_{K-3}=0$ by symmetry. If $p_{K-4}>0$, \eqref{eq:Ri} at $K-4$ gives $q_{K-5}>0$; similarly, $q_{K-4}>0$ gives $p_{K-5}>0$.
\item \emph{Largest indices $K$ for $i$ and $K-1$ for $j$.} Then \eqref{eq:Ri} at $K$ gives $q_{K-1}=e_K$, and at $K-1$ and $K-2$ gives $q_{K-3}=e_{K-1}+e_{K-2}$. If $p_{K-3}>0$, \eqref{eq:Ri} at $K-2$ and $K-3$ gives $q_{K-1}+q_{K-4}=e_{K-2}+e_{K-3}<e_K$, a contradiction. So $p_{K-3}=0$. If $q_{K-4}>0$, \eqref{eq:Rj} at $K-4$ gives $p_{K-5}>0$. If $p_{K-4}>0$, \eqref{eq:Ri} at $K-4$ gives $q_{K-4}\ge q_{K-3}-e_{K-4}>0$, and again $p_{K-5}>0$.
\end{itemize}
In all cases a density is positive at an index at most $K-5$, where $K$ is the largest of all the indices, so $\max(M_1,M_2)\ge3^5\min(m_1,m_2)$ and $\min(M_1,M_2)\ge81\min(m_1,m_2)$. This contradicts $M_i<54\,m_i$. Hence $S_i=[M_i/27,M_i]=[m_i,27m_i]$ for $i=1,2$.

\emph{Step 6: the constants.} Let $o$ and $\ell$ be the two players, with $m_o\le m_\ell$. Since $\Theta_\ell(3m_o)=\pi_o(m_o)>0$, $m_\ell<3m_o$. If $\zeta,3\zeta\in S_i$, then $\Theta_j(9\zeta)+\Theta_j(\zeta/3)=h_i(\zeta)+h_i(3\zeta)$. Applying this with $(i,\zeta)$ equal to $(o,3m_\ell)$, $(o,9m_o)$, $(\ell,3m_o)$ and $(\ell,m_\ell)$, and using $\pi_o(m_o)=\Theta_\ell(3m_o)$ and $\pi_\ell(27m_\ell)=\Theta_o(9m_\ell)$, we obtain
\begin{gather*}
h_o(3m_\ell)+h_o(9m_\ell)=1,\qquad h_o(9m_o)+h_o(27m_o)=1+h_o(m_o),\\
h_\ell(3m_o)+h_\ell(9m_o)=1,\qquad h_\ell(27m_\ell)=h_\ell(m_\ell)+h_\ell(3m_\ell).
\end{gather*}
These are the identities (I1)--(I4) of Lemma~\ref{lem:order}, with $\ell$ and $o$ in the roles of players $1$ and $2$. The last one is \eqref{eq:tstar} with $t=27m_\ell/c_\ell$, so $m_\ell=t^\star c_\ell/27$; the first one then gives $V_o$, the second one $m_o$, which is unique by the monotonicity of $\Lambda$ (Lemma~\ref{lem:order}), and the third one $V_\ell$. Suppose that $c_\ell<c_o$. With $\Lambda(m)=\frac1{c_o-9m}+\frac1{c_o-27m}-\frac1{c_o-m}$, the first two identities give
\begin{align*}
\Lambda(m_\ell)-\Lambda(m_o)=\frac1{c_o-27m_\ell}-\frac1{c_o-m_\ell}-\frac1{c_o-3m_\ell}<0,
\end{align*}
because $27m_\ell/c_o=t^\star c_\ell/c_o<t^\star$; so $m_\ell<m_o$, a contradiction. Hence $c_\ell\ge c_o$, and $m_1,m_2,V_1,V_2$ are the numbers defined before Lemma~\ref{lem:order}. Moreover $9m_\ell<27m_o<c_o$ gives $t^\star c_1<3c_2$, which is \eqref{eq:H}.

Finally, the supports and $h_1,h_2$ determine $\Theta_1$ and $\Theta_2$: on each orbit, the three equations $\pi_i=h_i$ at the points of $S_i$ give the values of $\Theta_j$ at the three points of $S_j$, by \eqref{eq:sol3} if $S_i$ and $S_j$ have the same indices, and one after the other if the indices are shifted by one. The equilibrium of Theorem~\ref{thm:mixed-costs} satisfies the same equations, so the two coincide.
\end{proof}

\vskip 0.5cm

\hskip 0.5cm In regime R4c, the semi-pure equilibria exist iff $\bar\sigma\ge3c_2$, that is, by \eqref{eq:star2}, iff
\begin{align*}
(c_1-3c_2)\Bigl(\frac1{c_1-L/3}+\frac1{c_1-c_2/3}\Bigr)\ge1 .
\end{align*}
This holds for every $L$ as soon as $c_1\ge\frac{23+8\sqrt7}9\,c_2\approx4.907\,c_2$, so the condition $c_1\ge5c_2$ of Theorem~\ref{thm:semipure} is close to the best one that does not depend on $L$. When $3c_2\le\bar\sigma$ and $c_1<\frac3{t^\star}c_2$, the two types of equilibria coexist: player~$2$ obtains nothing in the first ones and a positive payoff in the other one.

\vskip 0.5cm

\subsection{$N$ bidders\label{subsec:N-costs}}

\hskip 0.5cm We now return to $N\ge2$ players, labelled so that $C_1\le C_2\le\dots\le C_N$. In the game without costs of \cite{RianeI}, the sum of the payoffs is constant, so that the game is reciprocally upper semicontinuous, and it is better-reply secure in pure strategies; its payoffs, however, are not weakly lower semicontinuous. With costs, the first property is lost, the second one is lost in a large region of costs (Proposition~\ref{prop:no-brs} below), and the third failure remains.

\begin{enumerate}
\item \textbf{The sum of the payoffs is not reciprocally upper semicontinuous.} Let $N=2$, $C_1<C_2$ and $C_1<a<\min(C_2,E)$. At the tie $(a,a)$ the vector of payoffs is $\bigl(\frac12(a-C_1),\frac12(a-C_2)\bigr)$, whereas, for $x_1\downarrow a$, player~$1$ wins alone (Lemma~\ref{WinningRegion}(i)) and the vector of payoffs tends to $(a-C_1,0)$. Each component of the first vector is at most the corresponding component of the second, without equality, so reciprocal upper semicontinuity fails, and so does the upper semicontinuity of the sum.

\item \textbf{Weak lower semicontinuity fails}, as in \cite{RianeI}, as soon as $C_i<E$ for some player $i$; the counterexample of \cite{RianeI} carries over: let $x^\circ=\frac{(N-1)A+NE}{2N-1}$, take $\bar x_i\in[x^\circ,E[$ with $\bar x_i>C_i$, and set $y_0=\frac{(2N-1)\bar x_i-NE}{N-1}\in[A,\bar x_i[$.
\begin{itemize}
\item \emph{Fixed point:} if all the opponents bid $y_0$, then $P=\bar x_i$ and $\widetilde g_i(\bar x_i,\mathbf{x}_{-i})=\bar x_i-C_i>0$; for $x_i<\bar x_i$ close to $\bar x_i$, player~$i$ still wins and $\widetilde g_i\to\bar x_i-C_i$, while for $x_i>\bar x_i$ he is not eligible and $\widetilde g_i=0$. The inequality of weak lower semicontinuity requires $\lambda(\bar x_i-C_i)\ge\bar x_i-C_i$, i.e.\ $\lambda=1$.
\item \emph{Tie:} if one opponent bids $\bar x_i$ and the $N-2$ others bid $y_0$, the two highest bids are eligible and $\widetilde g_i(\bar x_i,\mathbf{x}_{-i})=\frac12(\bar x_i-C_i)$; for $x_i<\bar x_i$ close to $\bar x_i$ the opponent bidding $\bar x_i$ wins and $\widetilde g_i=0$, while for $x_i>\bar x_i$ close to $\bar x_i$ player~$i$ is still eligible and wins, $\widetilde g_i\to\bar x_i-C_i$. The inequality requires $(1-\lambda)(\bar x_i-C_i)\ge\frac12(\bar x_i-C_i)$, i.e.\ $\lambda\le\frac12$.
\end{itemize}
No $\lambda$ can be chosen uniformly with respect to $\mathbf{x}_{-i}$.
\end{enumerate}

Let us now introduce the sets of discontinuities of $\widetilde g_i$:
\begin{enumerate}
\item \textbf{Hypersurfaces of ties:}
    \begin{align}
    \label{eqn:7}
    \mathcal{T}_i = \left\lbrace (x_1,\dots,x_N) \in [A,B]^N \;\middle|\; \exists n, \, 1 \le n \le N-1, \, x_i = x_k \text{ for } k \in J_n(i), \text{ and } \widetilde{g}_i(x_1,\dots,x_N) = \frac{1}{n+1}(x_i -C_i) \right\rbrace
    \end{align}

\item \textbf{Hypersurfaces of fixed points:}
    \begin{align}
    \label{eqn:8}
    \mathcal{F}_i = \left\lbrace (x_1,\dots,x_N) \in [A,B]^N \;\middle|\; x_i = t(\mathbf{x}_{-i}), \quad \widetilde{g}_i(x_1,\dots,x_N) = x_i -C_i \right\rbrace
    \end{align}

\item \textbf{Hypersurfaces of transition points:}
    \begin{align}
    \label{eqn:9}
    \mathcal{P}_i = \left\lbrace (x_1,\dots,x_N) \in [A,B]^N \;\middle|\; \exists j\neq i, \ x_i = (2N-1)x_j - \sum_{k\neq i,j} x_k - N E, \quad \widetilde{g}_i(x_1,\dots,x_N) = 0 \right\rbrace
    \end{align}
    that is, $x_j=P$: the eligibility of player $j$ changes with $x_i$.
\end{enumerate}

In \cite{RianeI}, the game without costs is better-reply secure in pure strategies, whereas its mixed extension is not payoff secure for any $N$, and not better-reply secure for $N=2$. With costs, better-reply security \citep{Reny1999} fails in pure strategies as well:

\vskip 0.5cm

\begin{proposition}{\textbf{failure of better-reply security}\label{prop:no-brs}\\}
Let $N\ge2$, $A<E<B$ and $A\le C_1\le\dots\le C_N\le B$. If
\begin{align*}
\max\bigl(C_1,E\bigr)<C_2,
\end{align*}
then the game with costs and its mixed extension are not better-reply secure. For $N=2$, this covers regime R2 and regime R3 with $C_2>E$.
\end{proposition}

\vskip 0.5cm

\begin{proof}
Let $\Delta([A,B])$ be the set of Borel probability measures on $[A,B]$ (weak$^\ast$ topology) and $\widetilde{G}_i(\mu)=\int\widetilde g_i\,d(\mu_1\otimes\dots\otimes\mu_N)$ the payoff of the mixed extension. Since $\widetilde g_i$ is bounded and Borel, $\widetilde{G}_i$ is well defined, and $\widetilde{G}_i(\delta_{\mathbf{x}})=\widetilde g_i(\mathbf{x})$ for every pure profile $\mathbf{x}$.

By the labelling, $C_k\ge C_2$ for every $k\ne1$; fix
\begin{align*}
z\in\,\bigl]\max(C_1,E),\,C_2\bigr] .
\end{align*}
Note that $z\le C_2\le B$. Let $\mathbf{x}^\ast=(z,\dots,z)$ and $\mu^\ast=\delta_{\mathbf{x}^\ast}=(\delta_z,\dots,\delta_z)$.

\begin{enumerate}
\item\emph{$\mu^\ast$ is not an equilibrium.} At $\mathbf{x}^\ast$ we have $P=\frac{E+z}{2}<z$, since $z>E$, so all bids are above $P$ and tie: every player gets the share $\frac{1}{N}$, hence $\frac{z-C_1}{N}$ for player~$1$. If player~$1$ bids $z-\varepsilon$ (the pure bid $\delta_{z-\varepsilon}$ is an admissible mixed deviation) with $0<\varepsilon<\frac{N(z-E)}{2N-1}$, then all bids are still above the new reference price, and he wins alone: his payoff is $z-\varepsilon-C_1>\frac{z-C_1}{N}$ for $\varepsilon$ small, because $z>C_1$ and $N\ge2$.

\item\emph{The limit payoff.} Let $\mathbf{x}^n$ be the pure profile in which player~$1$ bids $z-\frac1n$ and the others bid $z$. Then $\mathbf{x}^n\to\mathbf{x}^\ast$, hence $\delta_{\mathbf{x}^n}\to\delta_{\mathbf{x}^\ast}=\mu^\ast$ weak$^\ast$ (for every continuous $f$, $\int f\,d\delta_{x^n_j}=f(x^n_j)\to f(x^\ast_j)$). For large $n$ all bids are above $P$, the lowest bid $z-\frac1n$ wins, and $\widetilde{G}(\delta_{\mathbf{x}^n})=\widetilde g(\mathbf{x}^n)$ equals $\bigl(z-\tfrac1n-C_1\bigr)$ for player $1$ and $0$ for the others. Hence
$(\mu^\ast,g^\ast)$, with $g^\ast_1=z-C_1$ and $g^\ast_k=0$ ($k\ne1$), belongs to the closure of the graph of the vector payoff function $\widetilde{G}$ (and $(\mathbf{x}^\ast,g^\ast)$ to that of $\widetilde g$).

\item\emph{No player can secure more than $g^\ast_i$.} Fix a player $i$ and choose a player $j\ne i$ as follows: $j=1$ if $i\ne1$, and $j$ is any other player if $i=1$. For $0<\eta<\frac{N(z-E)}{2N-2}$ let $\rho_\eta$ be the profile of the $N-1$ opponents
of $i$ in which $j$ bids $z-\eta$ and the $N-2$ others bid $z$. As in Step~2, $\delta_{\rho_\eta}\to\mu^\ast_{-i}$ weak$^\ast$ as $\eta\to0$, so every neighbourhood of $\mu^\ast_{-i}$ contains $\delta_{\rho_\eta}$ for $\eta$ small.

Suppose player~$i$ bids $x$ against $\rho_\eta$ and has a positive share of the contract. By \eqref{eqn:5}, either $x\le P$, which means $x\le t(\rho_\eta)$ with
\begin{align*}
t(\rho_\eta)=\frac{NE+(z-\eta)+(N-2)z}{2N-1},
\end{align*}
or $x>P$, which can win only if all other bids are above $P$ and $x$ is the lowest of them, so $x\le z-\eta$. Moreover
\begin{align*}
t(\rho_\eta)<z-\eta\iff NE<Nz-(2N-2)\eta ,
\end{align*}
which holds because $\eta<\frac{N(z-E)}{2N-2}$. In both cases a winning bid satisfies $x\le z-\eta$, so its margin is at most $z-\eta-C_i$ and, the share being at most~$1$, $\widetilde g_i(x,\rho_\eta)\le\max(0,\,z-\eta-C_i)$ for every pure bid $x$.
\begin{itemize}
\item If $i\ne1$: $C_i\ge C_2\ge z$, so $\widetilde g_i(x,\rho_\eta)\le0=g^\ast_i$ for every $x$.
\item If $i=1$: $\widetilde g_1(x,\rho_\eta)\le z-\eta-C_1<z-C_1=g^\ast_1$ for every $x$.
\end{itemize}
Now let $\mu_i\in\Delta([A,B])$ be any mixed strategy. By Fubini,
\begin{align*}
\widetilde{G}_i(\mu_i,\delta_{\rho_\eta})=\int\widetilde g_i(x,\rho_\eta)\,d\mu_i(x)\le\sup_x\widetilde g_i(x,\rho_\eta),
\end{align*}
so the same bounds hold for $\widetilde{G}_i(\mu_i,\delta_{\rho_\eta})$. Hence for every $\alpha>g^\ast_i$, every $\mu_i$ and every neighbourhood of $\mu^\ast_{-i}$ there is a profile in it ($\delta_{\rho_\eta}$ with $\eta$ small) against which $\mu_i$ earns less than $\alpha$: no player can secure a payoff strictly above $g^\ast_i$, neither with pure nor with mixed strategies.
\end{enumerate}
Since $\mu^\ast$ is not an equilibrium, the mixed extension is not better-reply secure; the same proof with pure strategies only shows that the game itself is not better-reply secure.
\end{proof}

\vskip 0.5cm

\hskip 0.5cm Quasiconcavity fails as well, for every cost vector.

\vskip 0.5cm

\begin{proposition}{\textbf{failure of quasiconcavity}\label{prop:noqc}\\}
Let $N\ge2$, $A<E<B$, and let $i$ be a player with cost $C_i\in[A,B]$. There is a profile $\mathbf{x}_{-i}$ of the opponents such that $x\mapsto\widetilde g_i(x,\mathbf{x}_{-i})$ is not quasiconcave on $[A,B]$.
\end{proposition}

\vskip 0.5cm

\begin{proof}
Let all the opponents bid the same $y\in\,]A,E[$, and put
\begin{align*}
r=(N+1)y-NE,\qquad t=t(y,\dots,y)=\frac{(N-1)y+NE}{2N-1},
\end{align*}
so that $r<y<t<E$ since $y<E$. When player~$i$ bids $x$, the opponents are eligible iff $x\ge r$, and $x$ is eligible iff $x\le t$. Hence $x$ wins alone iff $x\in[A,r[\,\cup\,]y,t]$, shares the contract with $N$ players at $x=y$, and loses on $[r,y[\,\cup\,]t,B]$.
\begin{itemize}
\item \emph{Case $C_i<E$.} Choose $y\in\,]A,E[$ with $y>\frac{C_i+NE}{N+1}$, so that $r>C_i$, and $\alpha\in\,]0,r-C_i[$. The bids $C_i+\alpha$ and $t$ give a payoff at least $\alpha$, whereas every $z\in[r,y[$, which lies between them, gives $0<\alpha$. The upper level set $\{\widetilde g_i(\cdot,\mathbf{x}_{-i})\ge\alpha\}$ is not convex.
\item \emph{Case $C_i\ge E$.} Every winning bid lies below $t<E\le C_i$ and gives a negative payoff, and so does the tie at $y$. The upper level set $\{\widetilde g_i(\cdot,\mathbf{x}_{-i})\ge0\}$ therefore equals $[\max(A,r),y[\,\cup\,]t,B]$, which is not convex.
\end{itemize}
\end{proof}

\vskip 0.5cm

For instance, for $N=2$, $A=0$, $E=1$ and $C_1=0.2$, the opponent's bid $y=0.9$ gives $r=0.7$, $t\approx0.967$, and the bids of player~$1$ with payoff at least $0.45$ form $[0.65,0.7[\,\cup\,]0.9,0.967]$. Yet for $C_2=0.9$ the cost pair lies in regime R4b, and $(0.7,0.1)\in\mathcal E$ is a pure equilibrium.

\vskip 0.5cm

\subsubsection{Pure equilibria for $N$ players}

\hskip 0.5cm These failures do not prevent existence. We now determine all the pure equilibria of the $N$-player game with costs, in two stages. Theorem~\ref{thm:charpure} tells which profiles are equilibria; Theorems~\ref{thm:pureNabove} and \ref{thm:pureNbelow} then tell for which costs such a profile exists.\\

For a profile $\mathbf{x}$ and a player $j$ we write
\begin{align*}
x^{\min}_{-j}=\min_{k\neq j}x_k ,\qquad \theta_j=\max\bigl(t(\mathbf{x}_{-j}),x^{\min}_{-j}\bigr),
\end{align*}
where $t(\mathbf{x}_{-j})$ is the fixed point \eqref{eqn:5}. Lemma~\ref{lem:bestwin} below shows that $\theta_j$ is the best bid with which player~$j$ can win: either as the highest eligible bid, up to $t(\mathbf{x}_{-j})$, or as the lowest bid when no bid is eligible, just below $x^{\min}_{-j}$. Since $2NP=\sum_kx_k+NE$, we have
\begin{align}
\label{eqn:10}
t(\mathbf{x}_{-j})=\frac{2NP-x_j}{2N-1},
\end{align}
so that $t(\mathbf{x}_{-j})$ depends on the profile only through $P$ and the own bid $x_j$. Moreover $t(\mathbf{x}_{-j})=\frac{N-1}{2N-1}\,\frac{\sum_{k\neq j}x_k}{N-1}+\frac{N}{2N-1}\,E\in\,]A,B[$.

\vskip 0.5cm

\begin{lemma}{\textbf{best winning bids}\label{lem:bestwin}\\}
Fix a profile $\mathbf{x}$ and a player $j$.
\begin{enumerate}
\item[(a)] Every bid $x\in[A,B]$ with $g_j(x,\mathbf{x}_{-j})>0$ satisfies $x\le\theta_j$.
\item[(b)] For every $\varepsilon>0$ there is a bid $x\in[A,B]$ with $x>\theta_j-\varepsilon$ and $g_j(x,\mathbf{x}_{-j})=1$.
\end{enumerate}
Consequently,
\begin{align*}
\sup_{x\in[A,B]}\widetilde g_j(x,\mathbf{x}_{-j})=\max\bigl(0,\theta_j-C_j\bigr).
\end{align*}
\end{lemma}

\vskip 0.5cm

\begin{proof}
Write $t=t(\mathbf{x}_{-j})$ and $P(x)$ for the reference price when $j$ bids $x$, so that $P(x)=t+\frac{x-t}{2N}$ and $x\le P(x)\iff x\le t$.

(a) If $x>t$, the bid $x$ is not eligible, and it obtains a share only if no bid is eligible and $x$ is the lowest bid, which requires $x\le x^{\min}_{-j}$.

(b) Let $x\in\,]t-\varepsilon,t[$ be larger than every opponent's bid lying below $t$. Then $x$ is eligible, and every eligible opponent's bid $y$ satisfies $y\le P(x)<t$, hence $y<x$: player~$j$ wins alone. If $x^{\min}_{-j}>t$, every $x\in\,]t,x^{\min}_{-j}[$ is not eligible, every opponent's bid satisfies $x_k\ge x^{\min}_{-j}>x>P(x)$, and $x$ is the lowest bid: player~$j$ again wins alone. Since $t>A$, such bids exist in $[A,B]$.

For the last statement: a share is at most~$1$ and $x-C_j\le\theta_j-C_j$ whenever the share is positive, so every bid gives at most $\max(0,\theta_j-C_j)$; the bid $C_j$ gives $0$; and by (b) some bids give payoffs arbitrarily close to $\theta_j-C_j$.
\end{proof}

\vskip 0.5cm

\begin{theorem}{\textbf{pure equilibria: characterization of the profiles}\label{thm:charpure}\\}
Let $N\ge2$. A profile $\mathbf{x}\in[A,B]^N$, whose winning bid is denoted by $w$, is a Nash equilibrium of the game with costs if and only if one of the following holds.
\begin{enumerate}
\item[(i)] \emph{Single winner.} Player $i$ wins alone ($x_k\neq w$ for $k\neq i$), and
\begin{align*}
w=P,\qquad w\ge C_i,\qquad x^{\min}_{-i}<w,\qquad \theta_j\le C_j\ \text{ for every } j\neq i.
\end{align*}
\item[(ii)] \emph{Tie.} At least two players share the contract, every winner $i$ has $C_i=w$, and $\theta_j\le C_j$ for every player $j$.
\end{enumerate}
In case (ii), all the payoffs vanish.
\end{theorem}

\vskip 0.5cm

\hskip 0.5cm In words: a single winner bids exactly the reference price, and no loser has a winning bid above his cost; when the contract is shared, the winners bid their own cost and earn nothing.

\vskip 0.5cm

\begin{proof}
Bidding $C_j$ gives player~$j$ the payoff $0$, so equilibrium payoffs are nonnegative.

\emph{Necessity.} A loser has payoff $0$, so Lemma~\ref{lem:bestwin}(b) gives $\theta_j\le C_j$. Let $\mathcal W$ be the set of winners, $k=|\mathcal W|$.
\begin{itemize}
\item If $k=1$, $\mathcal W=\{i\}$: by Lemma~\ref{lem:bestwin}(a), $w\le\theta_i$, and by Lemma~\ref{lem:bestwin}(b), $w-C_i\ge\theta_i-C_i$; hence $w=\theta_i$. If $w$ were not eligible, it would be the unique lowest bid, so $w<x^{\min}_{-i}$, and $w>t(\mathbf{x}_{-i})$, which contradicts $w=\theta_i$. Hence $w\le t(\mathbf{x}_{-i})$, so $w=t(\mathbf{x}_{-i})$, that is $w=P$ by \eqref{eqn:5}; moreover $x^{\min}_{-i}\le\theta_i=w$ and $x^{\min}_{-i}\neq w$, so $x^{\min}_{-i}<w$. Finally $w\ge C_i$ since the payoff is nonnegative.
\item If $k\ge2$: each winner gets $\frac{w-C_i}{k}\ge0$, and by Lemma~\ref{lem:bestwin}, $\frac{w-C_i}{k}\ge\theta_i-C_i\ge w-C_i$, which forces $w=C_i$, and then $\theta_i\le C_i$.
\end{itemize}

\emph{Sufficiency.} By Lemma~\ref{lem:bestwin}, any deviation of player~$j$ gives at most $\max(0,\theta_j-C_j)$. In case (ii) and for the losers of case (i), this bound is $0$, the current payoff. In case (i), $\theta_i=\max(w,x^{\min}_{-i})=w$, so the winner cannot get more than $w-C_i$, his current payoff.
\end{proof}

\vskip 0.5cm

\begin{lemma}{\textbf{exchange of bids}\label{lem:swap}\\}
If $\mathbf{x}$ is an equilibrium of type (i) with winner $i$, and $a$ is a player with $C_a\le C_i$, the profile obtained by exchanging the bids of $i$ and $a$ is an equilibrium of type (i) with winner $a$.
\end{lemma}

\vskip 0.5cm

\begin{proof}
The exchange leaves $P$ and the multiset of bids unchanged, so $a$ wins alone at $w=P$ with $w\ge C_i\ge C_a$, and the bids of his opponents form the former multiset of the opponents of $i$, so $x^{\min}_{-a}<w$. The other players keep their bids, their opponents' bids form the same multiset, and by \eqref{eqn:10} their thresholds are unchanged. Player $i$ now holds the former bid of $a$, so, by \eqref{eqn:10}, $\theta_i$ takes the former value of $\theta_a$, which is at most $C_a\le C_i$.
\end{proof}

\vskip 0.5cm

\hskip 0.5cm Theorem~\ref{thm:charpure} tells which profiles are equilibria. We now determine for which costs such a profile exists; this replaces a search in $[A,B]^N$ by conditions on the costs and, when $C_1<E$, on the single number $w=P$.\\

In an equilibrium of type (i), Lemma~\ref{lem:swap} allows us to take player~$1$ as the winner, with $w=P$. Two constraints then bear on the bids of the losers $j=2,\dots,N$. First, by \eqref{eqn:10}, the condition $t(\mathbf{x}_{-j})\le C_j$ reads $x_j\ge2Nw-(2N-1)C_j$. Second, since $\sum_kx_k=2NP-NE$, their bids add up to $(2N-1)w-NE$. For $w\in[A,B]$ and $j\ge2$ we therefore put
\begin{align}
\label{eqn:11}
\ell_j(w)=\max\bigl(A,\,2Nw-(2N-1)C_j\bigr),\qquad \Xi(w)=(2N-1)w-NE-\sum_{j=2}^N\ell_j(w).
\end{align}
Thus $\ell_j(w)$ is the lowest bid that a loser $j$ can make when $P=w$, and $\Xi(w)\ge0$ means that these lowest bids leave room for the required sum. The function $\Xi$ is concave and piecewise linear.

\vskip 0.5cm

\begin{theorem}{\textbf{costs for which a pure equilibrium exists, $C_1\ge E$}\label{thm:pureNabove}\\}
Let $N\ge2$ and $E\le C_1\le\dots\le C_N\le B$. A pure equilibrium exists if and only if
\begin{align*}
\text{(a)}\ \ C_1=C_2,\qquad\text{or}\qquad\text{(b)}\ \ N\ge3\ \text{ and }\ (2N-2)\,C_1<NE+(N-2)B .
\end{align*}
\end{theorem}

\vskip 0.5cm

\begin{proof}
\emph{Sufficiency of (a).} If $C_1=\dots=C_N=E$, the profile $(E,\dots,E)$ has $P=E$ and is an equilibrium of type (ii). If $C_1=C_2>E$, let players $1$ and $2$ bid $w=C_1$ and the others bid $w+\delta$, with $0<(N-1)\delta<N(w-E)$ and $w+\delta\le B$ (if $C_1=B$, all the costs equal $B$ and everybody bids $B$). Then $P<w$, no bid is eligible, players $1$ and $2$ tie at the lowest bid, $x^{\min}_{-j}=w\le C_j$ and $t(\mathbf{x}_{-j})\le\frac{(N-1)(w+\delta)+NE}{2N-1}<w\le C_j$ for every $j$: this is an equilibrium of type (ii). In the remaining case $C_1=C_2=E<C_N$, we have $N\ge3$ and (b) holds, since $E<B$.

\emph{Sufficiency of (b), when $C_N>C_1$.} Put $w=C_1$ and choose
\begin{align*}
y\in\Bigl[\max\bigl(A,\ 2Nw-(2N-1)C_N,\ (2N-1)w-NE-(N-2)B\bigr),\ w\Bigr[,
\end{align*}
which is possible because $A<E\le w$, $C_N>w$ and (b). Let player~$1$ bid $w$, player~$N$ bid $y$, and players $2,\dots,N-1$ bid $z=\frac{(2N-1)w-NE-y}{N-2}$. The choice of $y$ gives $z\le B$, and $z>w$ since $y<w\le(N+1)w-NE$. The bids sum to $2Nw-NE$, so $P=w$; player~$1$ wins alone with $w\ge C_1$ and $x^{\min}_{-1}=y<w$. For $2\le k\le N-1$, $t(\mathbf{x}_{-k})=\frac{2Nw-z}{2N-1}<w\le C_k$ and $x^{\min}_{-k}=y<w\le C_k$. For player~$N$, $t(\mathbf{x}_{-N})=\frac{2Nw-y}{2N-1}\le C_N$ by the choice of $y$, and $x^{\min}_{-N}=w<C_N$. Theorem~\ref{thm:charpure}(i) applies. If $C_N=C_1$, (a) holds.

\emph{Necessity.} Let $\mathbf{x}$ be an equilibrium and assume $C_1<C_2$.
\begin{itemize}
\item \emph{Type (i).} By Lemma~\ref{lem:swap} we may assume that player~$1$ wins, at $w\ge C_1\ge E$. Some player $j_0$ bids $x_{j_0}<w$, and the $N-2$ others bid at most $B$, so $(2N-1)w-NE=\sum_{k\neq1}x_k<w+(N-2)B$, i.e.\ $(2N-2)w<NE+(N-2)B$; since $w\ge C_1$, (b) holds (for $N=2$ this is impossible, since $w\ge E$).
\item \emph{Type (ii) with $w>P$.} Then $w$ is the lowest bid, so $x^{\min}_{-j}\ge w$ and $C_j\ge w$ for every $j$, while the $k\ge2$ winners have cost $w$: hence $C_1=C_2=w$, a contradiction.
\item \emph{Type (ii) with $w\le P$.} A winner $i$ satisfies $w\le t(\mathbf{x}_{-i})\le C_i=w$, so $w=P$. If player~$1$ wins, another winner has cost $w=C_1$, so $C_2=C_1$. Otherwise the $k\ge2$ winners have cost $w$, and $w>C_1$, since $w=C_1$ would give $C_2=C_1$; by \eqref{eqn:10}, $t(\mathbf{x}_{-1})\le C_1$ gives $x_1\ge2Nw-(2N-1)C_1>w$, and $x^{\min}_{-1}\le C_1<w$ shows that some loser bids at most $C_1$. Summing the bids, $2Nw-NE\le kw+C_1+(N-k-1)B$, so $(2N-k-1)C_1<(2N-k)w-C_1\le NE+(N-k-1)B$, and adding $(k-1)C_1\le(k-1)B$ gives (b); here $N\ge k+2\ge4$, since player~$1$ and the loser bidding at most $C_1$ are not winners.
\end{itemize}
\end{proof}

\vskip 0.5cm

\begin{theorem}{\textbf{costs for which a pure equilibrium exists, $C_1<E$}\label{thm:pureNbelow}\\}
Let $N\ge2$, $A\le C_1\le\dots\le C_N\le B$ and $C_1<E$. A pure equilibrium exists if and only if there is $w\in[C_1,E[$ such that
\begin{align*}
\Xi(w)\ge0\qquad\text{and}\qquad 2Nw-(2N-1)C_j\le B\quad\text{for } j=2,\dots,N.
\end{align*}
\end{theorem}

\vskip 0.5cm

\begin{proof}
\emph{Sufficiency.} Let $w$ be as in the statement. Since $\ell_j\ge A$, $\Xi(w)\ge0$ gives $(2N-1)w-NE\ge(N-1)A$, hence $w>A$. If $C_j=w$ for some $j\ge2$ and $w>C_1$, then $\ell_j$ is not constant near $w$, so the left derivative of $\Xi$ at $w$ is at most $(2N-1)-2N<0$; replacing $w$ by $w-\varepsilon$, with $\varepsilon$ small, keeps both conditions and makes $\Xi(w)>0$, and $\varepsilon$ can be chosen so that $w\neq C_j$ for all $j\ge2$. Since $\sum_{j\ge2}\ell_j(w)\le(2N-1)w-NE<(N-1)w\le(N-1)B$, we can choose bids $x_j\in[\ell_j(w),B]$, $j\ge2$, with $\sum_{j\ge2}x_j=(2N-1)w-NE$, all different from $w$ when $\Xi(w)>0$; when $\Xi(w)=0$ we take $x_j=\ell_j(w)$, which equals $w$ only if $C_j=w=C_1$. Let player~$1$ bid $w$. Then:
\begin{itemize}
\item the bids sum to $2Nw-NE$, so $P=w$, and the mean of the other bids is $\frac{(2N-1)w-NE}{N-1}<w$ because $w<E$, so some bid lies below $w$;
\item $x_j\ge\ell_j(w)$ gives $t(\mathbf{x}_{-j})\le C_j$ by \eqref{eqn:10};
\item $x^{\min}_{-j}\le x_1=w\le C_j$ for every $j\ge2$ with $C_j\ge w$. If $C_j<w$ and $x^{\min}_{-j}>C_j$, then $x_j\ge2Nw-(2N-1)C_j$ and the $N-2$ other bids exceed $C_j$, so $(2N-1)w-NE>2Nw-(N+1)C_j$, i.e.\ $(N+1)C_j>w+NE$; with $C_j<w$ this gives $w>E$, a contradiction.
\end{itemize}
By Theorem~\ref{thm:charpure}, $\mathbf{x}$ is an equilibrium: of type (i) with winner~$1$ if no bid equals $w$, and of type (ii) otherwise, the winners then having cost $w$.

\emph{Necessity.} Let $\mathbf{x}$ be an equilibrium with winning bid $w$. Type (ii) with $w>P$ is impossible: then $x^{\min}_{-j}\ge w$ forces $C_j\ge w$ for all $j$, and $w>P\ge\frac{E+w}{2}$ (all bids are at least $w$) gives $w>E>C_1$, contradicting $C_1\ge w$. In type (i), $w=P$; in type (ii) with $w\le P$, a winner $i$ satisfies $w\le t(\mathbf{x}_{-i})\le C_i=w$, so again $w=P$. We choose a winner $i$, equal to $1$ in case (i) by Lemma~\ref{lem:swap}. Every $k\neq i$ satisfies $\ell_k(w)\le x_k\le B$: for a loser by \eqref{eqn:10}, and for another winner because $x_k=w=C_k$. Hence $\sum_{k\neq i}\ell_k(w)\le(2N-1)w-NE$. Since $C_1\le C_i$ gives $\ell_1(w)\ge\ell_i(w)$, the same holds with $i$ replaced by $1$, and $\ell_i(w)\le B$ (if $i\ne1$, then $C_i=w$ and $\ell_i(w)=w$). So $\Xi(w)\ge0$, $2Nw-(2N-1)C_j\le B$ for $j\ge2$, and $w\ge C_1$.

It remains to obtain $w<E$. Assume $w\ge E$.
\begin{itemize}
\item If $C_2\ge E$, let $w_0=\max\bigl(C_1,x^\circ\bigr)<E$ and $y_0=\frac{(2N-1)w_0-NE}{N-1}\in[A,w_0[$. For $j\ge2$, $\frac{2Nw_0-y_0}{2N-1}=E-\frac{2N^2-4N+1}{(N-1)(2N-1)}(E-w_0)<E\le C_j$, i.e.\ $y_0\ge2Nw_0-(2N-1)C_j$, so $\ell_j(w_0)\le y_0\le B$ and $\Xi(w_0)\ge0$.
\item If $C_2<E\le w$, player~$2$ is not a winner, and for $\tilde w\ge C_2$ we have $2N\tilde w-(2N-1)C_2\ge\tilde w\ge A$, with equality only if $\tilde w=A$; hence $\ell_2$ has slope $2N$ on $]C_2,+\infty[$, and $\Xi$ is nonincreasing there. For $w'\in[C_2,E[$, close to $E$, we get $\Xi(w')\ge\Xi(w)\ge0$ and $2Nw'-(2N-1)C_j\le2Nw-(2N-1)C_j\le B$, with $w'\ge C_1$.
\end{itemize}
\end{proof}

\vskip 0.5cm

\begin{corollary}{\textbf{special cases}\label{cor:pureN}\\}
Let $N\ge2$.
\begin{enumerate}
\item[(a)] If $C_1<E\le C_2$, a pure equilibrium exists.
\item[(b)] If $C_1=\dots=C_N=C$, a pure equilibrium exists if and only if $C\ge E$.
\item[(c)] If $E\le C_1<C_2$, there is no pure equilibrium for $N=2$, whereas for $N\ge3$ a pure equilibrium exists if and only if $C_1<\frac{NE+(N-2)B}{2N-2}$.
\item[(d)] For $N=2$, Theorems~\ref{thm:pureNabove} and \ref{thm:pureNbelow} reduce to Propositions~\ref{prop:R1}, \ref{prop:R2}(a) and~\ref{prop:pure}.
\end{enumerate}
\end{corollary}

\vskip 0.5cm

\begin{proof}
(a) The point $w_0$ of the last step of the proof of Theorem~\ref{thm:pureNbelow} satisfies its conditions. (b) For $C\ge E$, use Theorem~\ref{thm:pureNabove}(a). For $C<E$ and $w\ge C$, $\ell_j(w)\ge2Nw-(2N-1)C$ gives $\Xi(w)\le(2N-1)w-NE-(N-1)\bigl(2Nw-(2N-1)C\bigr)=-(2N^2-4N+1)w+(2N^2-3N+1)C-NE\le N(C-E)<0$. (c) is Theorem~\ref{thm:pureNabove}. (d) For $N=2$, Theorem~\ref{thm:pureNabove} gives existence iff $C_1=C_2$, and the conditions of Theorem~\ref{thm:pureNbelow} read $\max\bigl(C_1,T(A)\bigr)\le w\le3C_2-2E$, $w<E$, which is the set $\mathcal E$.
\end{proof}

\vskip 0.5cm

\hskip 0.5cm When the conditions of Theorems~\ref{thm:pureNabove} and \ref{thm:pureNbelow} fail, the game has no pure equilibrium, and we turn to mixed equilibria.

\vskip 0.5cm

\subsubsection{Existence of an equilibrium for $N$ players\label{subsubsec:existN}}

\hskip 0.5cm We now prove the existence of an equilibrium in many cases where there is no pure one, and in particular whenever at most two costs are below $E$. For $C_1\ge E$, the semi-pure equilibria of regime R2 extend to $N$ players. For $C_1<E$, we construct equilibria in which two bidders compete, while the others place losing bids and are deterred from winning; the game then reduces to a two-player game.

\vskip 0.5cm

\begin{theorem}{\textbf{semi-pure equilibria for $N$ players, $C_1\ge E$}\label{thm:semipureN}\\}
Let $N\ge2$ and $E\le C_1<C_2\le\dots\le C_N\le B$. Let $\hat x\in\,]C_1,C_2]$ with $\hat x<B$, and let $\eta>0$ be such that
\begin{align*}
\hat x+\eta\le B,\qquad \eta\le\hat x-C_1,\qquad (N-1)\,\eta<N(\hat x-E).
\end{align*}
If player~$1$ bids $\hat x$, player~$2$ draws his bid from the uniform law on $[\hat x,\hat x+\eta]$ and players $3,\dots,N$ bid $\hat x+\eta$, the profile is a Nash equilibrium, with payoffs $(\hat x-C_1,0,\dots,0)$. Consequently, the game with costs has an equilibrium for every $N\ge2$ as soon as $C_1\ge E$.
\end{theorem}

\vskip 0.5cm

\begin{proof}
All the bids lie in $[\hat x,\hat x+\eta]$, so for every player $i$
\begin{align*}
t(\mathbf{x}_{-i})\le\frac{(N-1)(\hat x+\eta)+NE}{2N-1}<\hat x .
\end{align*}
By Lemma~\ref{lem:bestwin}(a), a bid with which player~$i$ wins is therefore at most $\hat x$, or at most $x^{\min}_{-i}$.
\begin{itemize}
\item\emph{Players $j\ge2$.} Since player~$1$ bids $\hat x$, $x^{\min}_{-j}\le\hat x$. A winning bid of player~$j$ is at most $\hat x\le C_2\le C_j$ and gives at most $0$. His own bid exceeds $\hat x$ almost surely, so it loses and gives $0$.
\item\emph{Player~$1$.} Let $Y$ be the bid of player~$2$; then $x^{\min}_{-1}=Y>\hat x$ almost surely. The bid $\hat x$ is not eligible and is the lowest one, so it wins almost surely and gives $\hat x-C_1$. A bid $x<\hat x$ gives at most $\max(0,x-C_1)<\hat x-C_1$. A bid $\hat x+s$ with $0<s\le\eta$ wins only if $Y\ge\hat x+s$, which has probability $1-\frac s\eta$, and gives at most
\begin{align*}
(\hat x-C_1+s)\Bigl(1-\frac s\eta\Bigr)=\hat x-C_1+s\Bigl(1-\frac{\hat x-C_1}{\eta}\Bigr)-\frac{s^2}{\eta}<\hat x-C_1 .
\end{align*}
A bid above $\hat x+\eta$ loses.
\end{itemize}
Such $\hat x$ and $\eta$ exist because $E\le C_1<C_2\le B$. If $C_1=C_2$, a pure equilibrium exists by Theorem~\ref{thm:pureNabove}(a).
\end{proof}

\vskip 0.5cm

\paragraph{A two-player game with another coefficient.}

\hskip 0.5cm Let $N=2$. In the distance $\zeta=E-x$, Lemma~\ref{WinningRegion}(i) says that, for bids below $E$, a bid at distance $\zeta$ beats a bid at distance $\zeta'$ iff $\zeta'<\zeta/3$ or $\zeta<\zeta'\le3\zeta$. We need the same game with $E$ replaced by a number $w$ and $3$ by a number $r$. Let $w\in\,]A,B]$, let $r\ge3$ and let $C_1\le C_2<w$. In the game $\Gamma_r(w)$, players $1$ and $2$ choose bids $w-\zeta$ in $[A,w[$; a bid at distance $\zeta$ beats a bid at distance $\zeta'$ iff
\begin{align}\label{eq:Gammar}
\zeta'<\zeta/r\qquad\text{or}\qquad\zeta<\zeta'\le r\zeta ,
\end{align}
a tie is shared equally, and the winner $i$ earns his bid minus $C_i$. We put
\begin{align*}
a_i=w-C_i\quad(a_1\ge a_2>0),\qquad R=w-A\ge a_1 ,
\end{align*}
and denote by $t_r$ the root in $]0,1[$ of
\begin{align}\label{eq:tr}
\frac1{1-t}=\frac1{1-t/r^2}+\frac1{1-t/r^3},
\end{align}
so that $t_3=t^\star$ by \eqref{eq:tstar}. The root is unique, because $(1-t)\bigl(\frac1{1-t/r^2}+\frac1{1-t/r^3}\bigr)$ decreases from $2$ to $0$ on $[0,1]$.

\vskip 0.5cm

\begin{proposition}{\textbf{equilibria of $\Gamma_r(w)$}\label{prop:ratio}\\}
Let $r\ge3$ and $a_1\ge a_2>0$. Then $\frac12<t_r<\frac r{2r-1}$, and $\Gamma_r(w)$ has an equilibrium, namely
\begin{enumerate}
\item[(a)] if $a_1<\frac r{t_r}a_2$, the mixed equilibrium of Theorem~\ref{thm:mixed-costs}, in which $E,c_1,c_2,t^\star$ are replaced by $w,a_1,a_2,t_r$ and $3,9,27$ by $r,r^2,r^3$;
\item[(b)] if $a_1\ge\frac r{t_r}a_2$ and $R\ge r^2a_2$, the pure bids at distances $ra_2$ (player~$1$) and $r^2a_2$ (player~$2$);
\item[(c)] if $a_1\ge\frac r{t_r}a_2$ and $R<r^2a_2$, the semi-pure equilibrium of Theorem~\ref{thm:semipure}, with the same replacements, that is
\begin{align*}
x^\dagger=w-ra_2,\qquad \omega=\frac{a_1-ra_2}{a_1-R/r},\qquad \mu_2=\omega\,\delta_A+\mu_h,
\end{align*}
where player~$1$ bids $x^\dagger$ and $\mu_h$ is atomless, carried by the distances of $[R/r^2,a_2]$, and gives the distances smaller than $u$ the mass $\frac{a_1-ra_2}{a_1-ru}-\omega$.
\end{enumerate}
In each case the payoffs are nonnegative, and the winning bid is almost surely larger than $C_1$.
\end{proposition}

\vskip 0.5cm

\begin{proof}
\emph{Bounds on $t_r$.} Let $\varphi(t)$ be the decreasing function above, so that $\varphi(t_r)=1$. Both fractions exceed $1$ for $t>0$, so $\varphi(\frac12)>1$ and $t_r>\frac12$. At $t=\frac r{2r-1}$ we have $\frac1{1-t}=2+\frac1{r-1}$, whereas $\frac1{1-t/r^2}=1+\frac1{(2r+1)(r-1)}$ and the last fraction is smaller; as $2r+1>2$, their sum is less than $2+\frac1{r-1}$, so $\varphi(t)<1$ and $t_r<\frac r{2r-1}$. In particular, in cases (b) and (c),
\begin{align}\label{eq:2r1}
a_1\ge\tfrac r{t_r}\,a_2>(2r-1)\,a_2 .
\end{align}

\emph{(a)} The proofs of Lemmas~\ref{lem:win} and \ref{lem:order} and of Theorem~\ref{thm:mixed-costs} remain valid with $3^k$ replaced by $r^k$. With $m_1=t_ra_1/r^3$, the condition $a_1<\frac r{t_r}a_2$ means $r^2m_1<a_2$, and the identities (I1)--(I4) are the definitions of $v_2,m_2,v_1$ and \eqref{eq:tr}. The value $3$ is used in the following inequalities only.
\begin{itemize}
\item In Lemma~\ref{lem:order}, to prove $m_2\le m_1$ when $r^3m_1<a_2$: with $X=c-r^3m_1\le r^3m_1(\frac1{t_r}-1)<r^3m_1$, since $t_r>\frac12$, one needs $X+(r^3-r)m_1\ge\sqrt2\,X$, which follows from $(\sqrt2-1)\,r^3\le r^3-r$, true for $r\ge3$.
\item In Steps~3 and 4, for the bids closest to $w$: $ra_2-2u+m_1>0$ for $u<rm_2<a_2/r^2$, and $ra_1-2u+m_2>0$ for $u<rm_2\le rm_1=t_ra_1/r^2$.
\item In Step~3, for $\zeta>r^4m_1$: $a_2-\zeta<a_2-rt_ra_1\le a_2(1-rt_r)<0$.
\item In Step~4, for $m_2\le\zeta<m_1$: $\psi(\zeta)=\frac{(r^3-r)\,v_1\,\zeta\,(a_1-\zeta)}{(a_1-r^3\zeta)(a_1-r\zeta)}$ is increasing, because $\zeta<a_1/r^3$ gives $\frac1\zeta>\frac{r^3}{a_1}>\frac1{a_1-\zeta}$.
\end{itemize}
The remaining steps, in particular the two tables of Step~2, are substitutions of the pieces of $\Theta_1,\Theta_2$ on bands whose order is given by $m_2\le m_1<rm_2$. The supports are at distances $[m_i,r^3m_i]$ with $r^3m_i<a_i$, so that $C_i$ is smaller than the bids of player~$i$; since $a_2\le a_1$, all the bids exceed $C_1$.

\emph{(b)} Player~$1$ wins by \eqref{eq:Gammar}, with the margin $a_1-ra_2>0$. A bid at a distance $\zeta<ra_2$ does not beat the distance $r^2a_2$, since $r\zeta<r^2a_2$; so player~$1$ cannot win at a higher price. Player~$2$ beats the distance $ra_2$ only if $\zeta>r^2a_2$ or $\zeta\ge a_2$, that is with a nonpositive margin.

\emph{(c)} The proof of Theorem~\ref{thm:semipure} remains valid with $3,9$ replaced by $r,r^2$. It uses $R\ge a_1>ra_2$ and $R<r^2a_2$, and inequality \eqref{P4}, which becomes
\begin{align*}
\frac{ra_2-R/r}{a_1-R/r}\le\frac{r^2a_2-a_1}{(r-1)a_1}\le\frac{a_1-ra_2}{a_1};
\end{align*}
the first inequality follows from $R\ge a_1$ and the second one is equivalent to $a_1\ge(2r-1)a_2$, which is \eqref{eq:2r1}.

In (b) and (c), player~$1$ wins almost surely, at the distance $ra_2<a_1$.
\end{proof}

\vskip 0.5cm

\begin{theorem}{\textbf{equilibria with two active bidders}\label{thm:twoactive}\\}
Let $N\ge3$, $C_1\le\dots\le C_N$ and $C_2<E$. Suppose that there are $w\in\,]C_2,E]$ and bids $y_3,\dots,y_N\in[A,B]$ such that
\begin{enumerate}
\item[(i)] $\displaystyle\sum_{j=3}^Ny_j=(2N-2)w-NE$;
\item[(ii)] $y_j\ge2Nw-(2N-1)C_j$ for $j=3,\dots,N$;
\item[(iii)] for every $j\ge3$, either $y_j\ge w$ or $y_j\le C_1$.
\end{enumerate}
Then the game with costs has a Nash equilibrium in which each player $j\ge3$ bids $y_j$ and players $1$ and $2$ play the equilibrium of $\Gamma_{2N-1}(w)$ given by Proposition~\ref{prop:ratio}. The payoffs of players $1$ and $2$ are those of $\Gamma_{2N-1}(w)$, and the others obtain $0$.
\end{theorem}

\vskip 0.5cm

\begin{proof}
Let players $1$ and $2$ bid $w-\zeta_1$ and $w-\zeta_2$. By (i), the reference price is
\begin{align}\label{eq:Pactive}
P=w-\frac{\zeta_1+\zeta_2}{2N},\qquad\text{so that, for }\{i,k\}=\{1,2\},\quad w-\zeta_i\le P\iff(2N-1)\,\zeta_i\ge\zeta_k .
\end{align}

\emph{Step 1: the outcome.} At the equilibrium of $\Gamma_{2N-1}(w)$, $\zeta_1,\zeta_2>0$. The larger of these two distances gives an eligible bid by \eqref{eq:Pactive}, so the highest eligible bid wins. A bid $y_j\ge w>P$ is not eligible. By \eqref{eq:Pactive}, between players $1$ and $2$ the distance $\zeta$ beats $\zeta'$ iff $\zeta<\zeta'\le(2N-1)\zeta$ or $(2N-1)\zeta'<\zeta$, which is \eqref{eq:Gammar} with $r=2N-1$; and this winning bid is almost surely larger than $C_1$, hence larger than every $y_j\le C_1$. So the contract is awarded as in $\Gamma_{2N-1}(w)$, and players $j\ge3$ lose.

\emph{Step 2: players $1$ and $2$.} Let player $i\in\{1,2\}$ deviate to $w-\zeta$, while $\zeta_k>0$. If $\zeta\le0$, he is not eligible by \eqref{eq:Pactive}, whereas his opponent is: he obtains $0$. If $\zeta>0$, one of the two bids is eligible, and player~$i$ obtains a share only if he obtains at least the same share in $\Gamma_{2N-1}(w)$. In both cases his expected payoff is at most the maximum of $0$ and of the payoff of a bid in $\Gamma_{2N-1}(w)$, hence at most his equilibrium payoff.

\emph{Step 3: players $j\ge3$.} By \eqref{eqn:10}, \eqref{eq:Pactive} and (ii),
\begin{align*}
t(\mathbf{x}_{-j})=\frac{2NP-y_j}{2N-1}=\frac{2Nw-\zeta_1-\zeta_2-y_j}{2N-1}<\frac{2Nw-y_j}{2N-1}\le C_j .
\end{align*}
So an eligible bid of player~$j$ is smaller than $C_j$ and gives at most $0$. A bid $x$ that is not eligible can win only if it is the lowest one; but then $x\le w-\zeta_1<E$, the mean of the bids is at least $x$, and $P\ge\frac{E+x}2>x$, a contradiction. No deviation gives a positive payoff.
\end{proof}

\vskip 0.5cm

\hskip 0.5cm The losing bids $y_j$ replace the estimate $E$ by the number $w$ in the competition between players $1$ and $2$: when these two players bid $w$, the reference price is $w$. Condition (ii) is the condition $y_j\ge\ell_j(w)$ of \eqref{eqn:11}, by which a loser is deterred. A pure equilibrium is the analogous situation with a single active bidder, in which the losing bids add up to $(2N-1)w-NE$.

\vskip 0.5cm

\begin{corollary}{\textbf{existence for $N$ players}\label{cor:existN}\\}
Let $N\ge3$ and $A\le C_1\le\dots\le C_N\le B$. The game with costs has a Nash equilibrium in each of the following cases:
\begin{enumerate}
\item[(a)] at most two bidders have a cost smaller than $E$, that is $C_3\ge E$;
\item[(b)] $C_3<E$, and the costs satisfy the condition of Theorem~\ref{thm:pureNbelow} or that of Theorem~\ref{thm:twoactive}.
\end{enumerate}
\end{corollary}

\vskip 0.5cm

\begin{proof}
If $C_1\ge E$, this is Theorem~\ref{thm:semipureN}; if $C_1<E\le C_2$, it is Corollary~\ref{cor:pureN}(a). If $C_2<E\le C_3$, take $w=E$ and $y_3=\dots=y_N=E$ in Theorem~\ref{thm:twoactive}: the sum is $(N-2)E=(2N-2)E-NE$, and $E\ge2NE-(2N-1)C_j$ because $C_j\ge E$. Case (b) is contained in the two theorems.
\end{proof}

\vskip 0.5cm

\hskip 0.5cm For instance, let $N=3$, $c_i=E-C_i$, $c_3>0$, and suppose that $A\le E-6c_1$. In Theorem~\ref{thm:twoactive}, (i) gives $y_3=4w-3E$, and with $\delta=E-w$ the conditions become $5c_3/2\le\delta<c_2$ and $c_1/4\le\delta\le(E-A)/4$. There is a pure equilibrium iff $7c_1\ge5(c_2+c_3)$, and Theorem~\ref{thm:twoactive} applies if $5c_3<2c_2$ and $c_1<4c_2$. So an equilibrium exists except perhaps if
\begin{align}\label{eq:open3}
7c_1<5(c_2+c_3)\qquad\text{and}\qquad 5c_3\ge2c_2 ,
\end{align}
that is, when the three costs are below $E$ and the three margins $c_i$ are of comparable size.

\vskip 0.5cm

\begin{remark}{\textbf{what remains open for $N\ge3$}\label{rem:openN}\\}
Theorem~\ref{thm:twoactive} cannot cover all the costs, because a bidder whose cost is close to those of the active bidders is never deterred. Suppose for instance that $C_1=\dots=C_N=C<E$, and put $c=E-C$. Then every player has a positive payoff in every equilibrium. Indeed, suppose that player~$j$ has the payoff $0$. Then $t(\mathbf{x}_{-j})\le C$ almost surely, since otherwise, by Lemma~\ref{lem:bestwin}(b), some bid larger than $C$ would win with positive probability; in other words, the distances $d_k=E-x_k$ satisfy $\sum_{k\ne j}d_k\ge(2N-1)c$. The winning bid is almost surely at least $C$. If it is eligible, its distance is at least $\frac1{2N}\sum_kd_k$ and at most $c$, so $\sum_kd_k\le2Nc$ and $d_j\le c$; this holds for every player whose payoff is $0$. If it is not eligible, it is the lowest bid and all the distances are at most $c$. A player whose payoff is positive bids at a distance smaller than $c$. Hence all the distances are at most $c$ almost surely, and $\sum_{k\ne j}d_k\le(N-1)c<(2N-1)c$, a contradiction.\\

When at least three bidders are active, the probability of winning depends on the sum of two or more random bids, and the recurrence \eqref{eq:R} is lost. The existence of an equilibrium is then open, as it is for $N\ge3$ in the game without costs of \cite{RianeI}, in which all the bidders are active as well, and, as there, the difficulty is the possible appearance of atoms. Indeed, the discontinuities of $\widetilde g_i=(x_i-C_i)\,g_i$ lie in the same finite union of hyperplanes as those of $g_i$, so that the proof of Proposition~5.5 of \cite{RianeI} applies without change: if a sequence of $\varepsilon_n$-equilibria of the game with costs, with $\varepsilon_n\to0$, converges weakly to an atomless profile, this profile is a Nash equilibrium. The regularization of \cite{RianeI} by a random estimated cost, on the other hand, rests on the theorem of \citet{Dasgupta1986}, which requires the sum of the payoffs to be upper semicontinuous; in \cite{RianeI} this follows from the constant-sum structure, which is lost with costs. For $N=3$ and equal costs, we computed approximate symmetric equilibria on grids of $60$ to $360$ intervals: the largest mass of an interval decreases from $0.058$ to $0.009$ and the payoff of each player remains close to $0.296\,c$. This suggests that an atomless equilibrium exists, but it is not a proof. Two weaker statements hold for every $N$ and all costs: an equilibrium exists if the bids are restricted to a finite set (Subsection~\ref{subsec:centimes}), and, by the theorem of \citet{SimonZame1990}, an equilibrium exists if the contract may be shared, at the profiles where the payoffs are discontinuous, according to a rule determined with the equilibrium.
\end{remark}

\vskip 0.5cm

\subsubsection{Discussion: existence beyond better-reply security and quasiconcavity}

\hskip 0.5cm The classical route to pure equilibria in discontinuous games is the theorem of \cite{Reny1999}: a compact game whose payoffs are quasiconcave in the own strategy and which is better-reply secure has a pure-strategy Nash equilibrium; and a game whose mixed extension is better-reply secure has a mixed equilibrium. In the game with costs, quasiconcavity fails for every cost vector (Proposition~\ref{prop:noqc}), and better-reply security fails, at least when $\max(C_1,E)<C_2$, both in pure strategies and for the mixed extension, which is quasiconcave by construction (Proposition~\ref{prop:no-brs}). The comparison with the results above shows that these properties do not explain the existence of equilibria in our game:
\begin{itemize}
\item \emph{Existence without the hypotheses.} When $\max(C_1,E)<C_2$, neither version of the theorem of \cite{Reny1999} applies, and yet an equilibrium exists for every $N$: a pure one if $C_1<E$ (Corollary~\ref{cor:pureN}(a)), and a semi-pure one if $C_1\ge E$ (Theorem~\ref{thm:semipureN}). In the analogue $E\le C_1<C_2$ of regime R2, a pure equilibrium even exists for $N\ge3$ under the condition of Corollary~\ref{cor:pureN}(c).
\item \emph{Opposite behaviour of the two properties.} In the game without costs, the game is better-reply secure in pure strategies \cite{RianeI} but has no pure equilibrium. Introducing costs destroys better-reply security and, at the same time, creates pure equilibria.
\end{itemize}
Better-reply security together with quasiconcavity is a sufficient condition, and our game shows how far it can be from the actual frontier of existence.\\

The mechanism behind the existence of pure equilibria is given by Lemma~\ref{lem:bestwin} and Theorem~\ref{thm:charpure}, which reduce the equilibrium conditions to finitely many linear inequalities. Two features of the Moroccan rule are at work.
\begin{enumerate}
\item \emph{The fixed point is attained.} Eligibility is defined by the weak inequality $x\le P$, so the highest winning bid of player~$j$ among eligible bids, $t(\mathbf{x}_{-j})$, is attained. On the contrary, winning as the lowest of ineligible bids has the supremum $x^{\min}_{-j}$, which is not attained, as in a Bertrand competition. This is why a single winner necessarily bids the fixed point $w=P$ (Theorem~\ref{thm:charpure}(i)), where his best reply exists.
\item \emph{Costs deter the losers.} A loser does not deviate as soon as his best winning bid does not exceed his cost, $\max\bigl(t(\mathbf{x}_{-j}),x^{\min}_{-j}\bigr)\le C_j$: winning would be unprofitable. Without costs, every win is worth $1$ and every loser wants to deviate, which is why the game of \cite{RianeI} has no pure equilibrium. The situation is that of a Bertrand competition with asymmetric costs, the most efficient bidder winning at a bid which the others cannot profitably beat; here the closedness of the eligibility rule makes this equilibrium exact rather than approximate.
\end{enumerate}

\vskip 0.5cm

These two features explain the regimes of Theorems~\ref{thm:pureNabove} and \ref{thm:pureNbelow}.
\begin{itemize}
\item If $C_1<E\le C_2$, the opponents of the winner can only win with bids below $E\le C_j$, so they are always deterred.
\item If all the costs are equal and below $E$, a loser has the same cost as the winner, while his best winning bid lies above the winning bid; he is never deterred, and there is no pure equilibrium (Corollary~\ref{cor:pureN}(b)).
\item If $E\le C_1<C_2$ and $N=2$, a profitable win requires a bid above $E$, which can only win as the lowest ineligible bid, whose supremum is not attained: there is no pure equilibrium. For $N\ge3$, a loser bidding low pulls the reference price down while the others push it up, so that the most efficient bidder sits exactly at the fixed point; the condition $(2N-2)C_1<NE+(N-2)B$ says that the other losers can push the reference price high enough with bids not exceeding $B$.
\end{itemize}

\vskip 0.5cm

The equilibria of Subsubsection~\ref{subsubsec:existN} rest on the same deterrence of the losers, with two active bidders instead of one (see the paragraph after Theorem~\ref{thm:twoactive}).

\vskip 0.5cm

\subsection{Prices rounded to the centime\label{subsec:centimes}}

\hskip 0.5cm In this paper the bids vary continuously in $[A,B]$. In practice the administration requires prices rounded to two decimals, so that the bids are multiples of $\delta=0.01$ dirham. We briefly discuss what this changes.\\

The game is then finite and has a mixed equilibrium for every $N$, by Nash's theorem. A pure equilibrium may also appear where there is none in the continuum. Let $E\le C_1\le C_2\le\dots\le C_N$, where $C_2$ is a multiple of $\delta$ and $C_2\ge C_1+2\delta$. Then the profile
\begin{align*}
x_1=C_2-\delta,\qquad x_j=C_2\quad(j\ge2)
\end{align*}
is a Nash equilibrium. Indeed $E\le C_2-2\delta$ and $\bar x<C_2$ give $P<C_2-\delta$, so no bid is eligible and player~$1$, who has the lowest bid, wins. Moreover $t(\mathbf{x}_{-i})<C_2$ for every $i$, so a bid of at least $C_2$ is never eligible. A player $j\ge2$ can therefore win only with a bid of at most $C_2-\delta<C_j$, at a loss. Player~$1$ earns less with a lower bid, loses with a bid above $C_2$, and obtains $\frac{C_2-C_1}{N}\le\frac{C_2-C_1}{2}\le C_2-\delta-C_1$ with the bid $C_2$. The efficient bidder undercuts his rival by one centime, a best bid that does not exist in the continuum.\\

\emph{An illustration for two bidders.} Take $A=-1$, $E=0$, $B=1$, as in the example of \cite{RianeI}, so that there are $201$ admissible bids $-1,-0.99,\dots,1$. The following table gives the equilibria of the rounded game in one example of each regime of the table of Subsection~\ref{subsec:two-costs}, with two examples in regime R4c, computed in exact arithmetic. In each example, all the pure equilibria are listed, by checking every pair of bids; when there is none, a mixed equilibrium was computed by the algorithm of \citet{LemkeHowson1964}, then checked against all the bids.

\begin{center}\small
\renewcommand{\arraystretch}{1.3}
\begin{tabular}{@{}p{1.1cm}p{2.9cm}p{6.2cm}p{4.2cm}@{}}
\hline
\textbf{Regime} & \textbf{Costs} & \textbf{Rounded game} & \textbf{Continuum}\\\hline
R1 & $C_1=C_2=0.5$ & $3$ pure equilibria: $(0.50,0.50)$, $(0.51,0.51)$, $(0.52,0.52)$ & unique equilibrium $(C,C)$\\[3pt]
R2 & $C_1=0.2$, $C_2=0.6$ & $40$ pure equilibria $(x,x+0.01)$, $x=0.21,\dots,0.60$ & no pure equilibrium; semi-pure ones, with $\hat x\in\,]0.2,0.6]$\\[3pt]
R3 & $C_1=-0.5$, $C_2=0.3$ & $132$ pure equilibria: $101$ with $x=-0.34,\dots,-0.01$, and $31$ of the form $(x,x+0.01)$, $x=0,\dots,0.30$ & pure ones for $x\in[-\frac13,0[$; semi-pure ones for $x\in[E-\bar\sigma,C_2]$, $\bar\sigma\approx0.378$\\[3pt]
R4a & $C_1=C_2=-0.5$ & no pure equilibrium; a symmetric mixed one on the $7$ bids $-0.22$, $-0.13$, $-0.10$, $-0.07$, $-0.04$, $-0.03$, $-0.02$, with payoff $0.2184$ & unique equilibrium, mixed, on $[-0.2597,-0.0096]$, with payoff $0.2202$\\[3pt]
R4b & $C_1=-0.5$, $C_2=-0.1$ & $19$ pure equilibria, in which player~$1$ bids $x=-0.34,\dots,-0.28$ and obtains from $0.16$ to $0.22$ & pure ones for $x\in[-\frac13,-0.3]$; semi-pure ones; a mixed one, with payoffs $(0.240,0.011)$\\[3pt]
R4c & $C_1=-0.5$, $C_2=-0.15$ & no pure equilibrium; a mixed one, on $9$ bids of $[-0.25,-0.01]$ for player~$1$ and $9$ bids of $[-0.09,-0.01]$ for player~$2$, with payoffs $(0.244,0.038)$ & unique equilibrium, mixed, with payoffs $(0.238,0.042)$\\[3pt]
R4c & $C_1=-0.6$, $C_2=-0.12$ & $1$ pure equilibrium, $(-0.34,-1)$, with payoffs $(0.26,0)$ & no pure equilibrium; semi-pure ones for $x\in[E-\bar\sigma,-0.36]$, $\bar\sigma\approx0.420$; a mixed one, with payoffs $(0.288,0.014)$\\\hline
\end{tabular}
\end{center}

\begin{figure}[ht]
\centering
\includegraphics[width=0.7\textwidth]{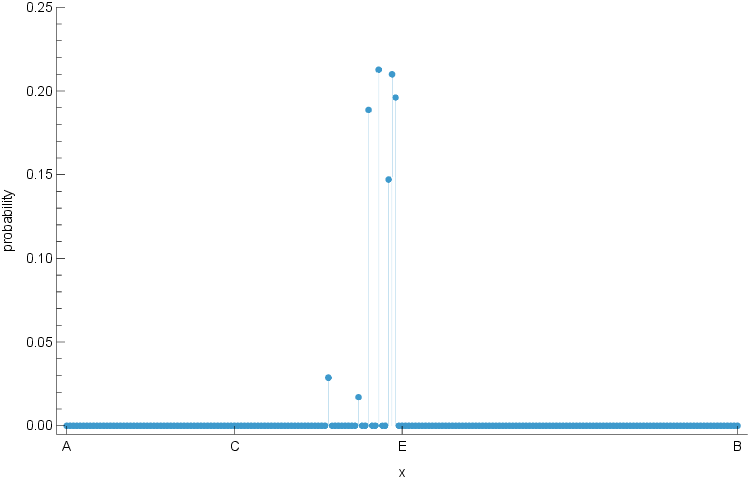}\\[2pt]
(a)\\[6pt]
\includegraphics[width=0.7\textwidth]{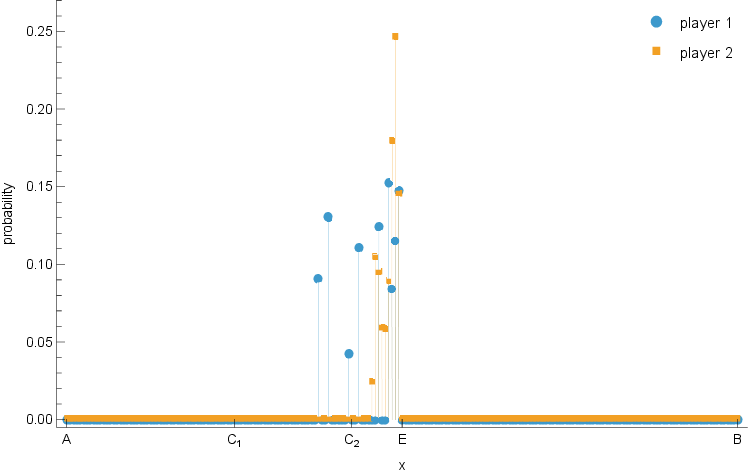}\\[2pt]
(b)
\caption{Equilibrium probability of each of the $201$ admissible bids in the game rounded to the centime, for $A=-1$, $E=0$, $B=1$. (a) Regime R4a, $C_1=C_2=-0.5$: both players use the same strategy. (b) Regime R4c, $C_1=-0.5$, $C_2=-0.15$.}
\label{fig:centimes}
\end{figure}

Figure~\ref{fig:centimes} shows the two mixed equilibria of the table.

Rounding thus creates pure equilibria in regimes R2 and R4c, where the continuum has none, and destroys the uniqueness of regime R1. In the second example of regime R4c, the bid $-0.34$ of player~$1$ beats the bid $A=-1$, and the best winning bid of player~$2$ against it, rounded down to the centime, is $-0.12=C_2$, with a zero margin; in the continuum, this equilibrium would require the bid $9C_2-8E=-1.08<A$. In regime R4a and in the first example of regime R4c, the equilibrium remains mixed and its payoffs are close to those of the continuum, although its supports are coarse: the highest bids of the continuous equilibria lie at distances from $E$ smaller than one centime, $t^\star c/27\approx0.0096$ in regime R4a.\\

Rounding thus settles existence in practice, and the equilibria of the rounded games also give equilibria of the continuous game, under a condition. Let $(S_m)$ be finite sets of equally spaced bids of $[A,B]$, containing $A$ and $B$, whose step tends to $0$, and let $\mu^m$ be an equilibrium of the game restricted to $S_m$. A subsequence converges weakly to some profile $\mu$. If $\mu$ is atomless, it is an equilibrium of the game with costs: for $x\in[A,B]$ and $s_m\in S_m$ with $s_m\to x$, the bid $s_m$ earns at most $G_i(\mu^m)$ against $\mu^m_{-i}$, and, by the extended continuous mapping theorem used in \cite{RianeI}, both sides converge along the subsequence, to the payoff of $x$ against $\mu_{-i}$ and to $G_i(\mu)$. If $\mu$ has atoms, the argument fails, and $\mu$ may or may not be an equilibrium, although the game with costs has many equilibria with atoms, pure or semi-pure. In regime R1, the equilibria $(C+\delta,C+\delta)$ of the rounded games converge to the equilibrium $(C,C)$; in regime R2, the equilibria $(C_2-\delta,C_2)$ converge to $(C_2,C_2)$, which is not an equilibrium of the continuous game, since player~$1$ then prefers a bid slightly below $C_2$ to the tie. For $N\ge3$, when the existence of an equilibrium is open (Remark~\ref{rem:openN}), the argument gives an equilibrium as soon as some limit of rounded equilibria is atomless; a limit with atoms may also be an equilibrium, but this must then be checked directly. We do not know whether either case occurs.\\

\emph{Why the continuum.} One centime is negligible compared with the amount of a public contract, and an equilibrium that rests on a difference of one centime depends on the unit of account rather than on the award rule: the equilibria $(C_2-\delta,C_2)$ of regime R2 disappear in the limit. The continuous game isolates what is due to the rule itself, and it leads to explicit equilibria.

\vskip 0.5cm

\section*{Declarations}

\subsection*{Conflict of interest}

The author declares no conflict of interest.

\subsection*{Author's contribution}

The author is the sole contributor to this work, including its conception, analysis and writing.

\subsection*{Funding}

No funding was received for conducting this study.

\subsection*{Availability of data and materials}

No external data were used. The computations were carried out with Wolfram Mathematica, and the code is available from the author upon request.

\subsection*{Declaration of generative AI and AI-assisted technologies in the writing process}

During the preparation of this work, the author used Claude (Anthropic) to improve the language of the manuscript, to check the proofs and to complete the description of the equilibria in the regimes summarized in the table of Subsection~\ref{subsec:two-costs}. After using this tool, the author reviewed, verified and edited all the content, and takes full responsibility for the content of the publication.

\bibliographystyle{plainnat}
\bibliography{BibliographieEco,BibliographieAjouts}

\end{document}